\documentclass{article}
\usepackage{microtype}
\usepackage{graphicx}
\usepackage{subcaption}
\usepackage{booktabs} 

\usepackage{hyperref}

\usepackage[preprint]{icml2026}
\hypersetup{pdfsubject={}}

\usepackage{amsmath}
\usepackage{amssymb}
\usepackage{mathtools}
\usepackage{amsthm}

\usepackage[capitalize,noabbrev]{cleveref}

\theoremstyle{plain}

\theoremstyle{definition}

\theoremstyle{remark}

\usepackage[textsize=tiny]{todonotes}

\usepackage{wrapfig}
\usepackage{subcaption}
\usepackage{graphicx}
\usepackage{float}
\usepackage[most]{tcolorbox}
\usepackage{xcolor}
\usepackage[capitalize,noabbrev]{cleveref}
\usepackage{enumitem}
\usepackage{lipsum}
\usepackage{makecell}
\usepackage{listings}
\usepackage{xurl}
\usepackage{fontawesome5}
\usepackage{stfloats}

\newcommand{\envname}{\textsc{PluribusBench}}
\newcommand{\nocollapse}{No Collapse}
\newcommand{\exploit}{Reward Max}

\icmltitlerunning{\envname{}: Can AI Agents Competently Represent Your Interests in Multi-Party Negotiations?}

\begin{document}

\twocolumn[
  \icmltitle{\envname{}: Can AI Agents Competently Represent Your Interests in Multi-Party Negotiations?}



  \icmlsetsymbol{equal}{*}

  \begin{icmlauthorlist}
    \icmlauthor{Alan Zhu}{berkeley}
    \icmlauthor{Joseph E. Gonzalez}{berkeley}
  \end{icmlauthorlist}
    
  \icmlaffiliation{berkeley}{University of California, Berkeley}
    
  \icmlcorrespondingauthor{Alan Zhu}{aczhu@berkeley.edu}

  \icmlkeywords{Large Language Models, Multi-Agent Systems, Multi-Agent Coordination, Multi-Agent Competition}

  \vskip 0.3in
]



\printAffiliationsAndNotice{Code: \href{https://github.com/az1326/pluribus_bench}{\texttt{github.com/az1326/pluribus\_bench}}; data: \href{https://huggingface.co/datasets/aczhu/pluribus_bench}{\texttt{huggingface.co/datasets/aczhu/pluribus\_bench}}}

\begin{abstract}
LM agents will soon be tasked with advancing their user's interests against those of others, such as in scheduling, sales, or even diplomacy.
However, most existing evaluations of agents in mixed-motive environments focus on collective outcomes or involve at most a few parties.
We introduce \envname{}, a suite of six consensus-building environments in which up to 20 agents with different preferences negotiate in real-time to reach consensus.
Evaluating six LMs across 3,600 games, we find that agents are not competent at representing user interests.
Agents prompted to maximize reward can be exploited by strategically prompted agents that achieve up to 76\% higher reward.
Moreover, agents do not truly understand strategic prompts: when all agents are strategically prompted, global reward collapses by up to 84\%.
Further analysis including more prompts reveals sensitivity to framing and a bias toward early proposals that can be exploited by non-AI programmatic agents.
While more recent models appear more robust, older ``weaker'' models still beat them in some settings.
Finally, we explore mechanisms and self-play prompt optimization for mitigating these failures.
We release all logs, comprising over 700{,}000 agent actions and 89M generated tokens.
\end{abstract}

\section{Introduction}
\label{sec:introduction}

\begin{figure}[t!]
  \centering
  \includegraphics[width=\linewidth]{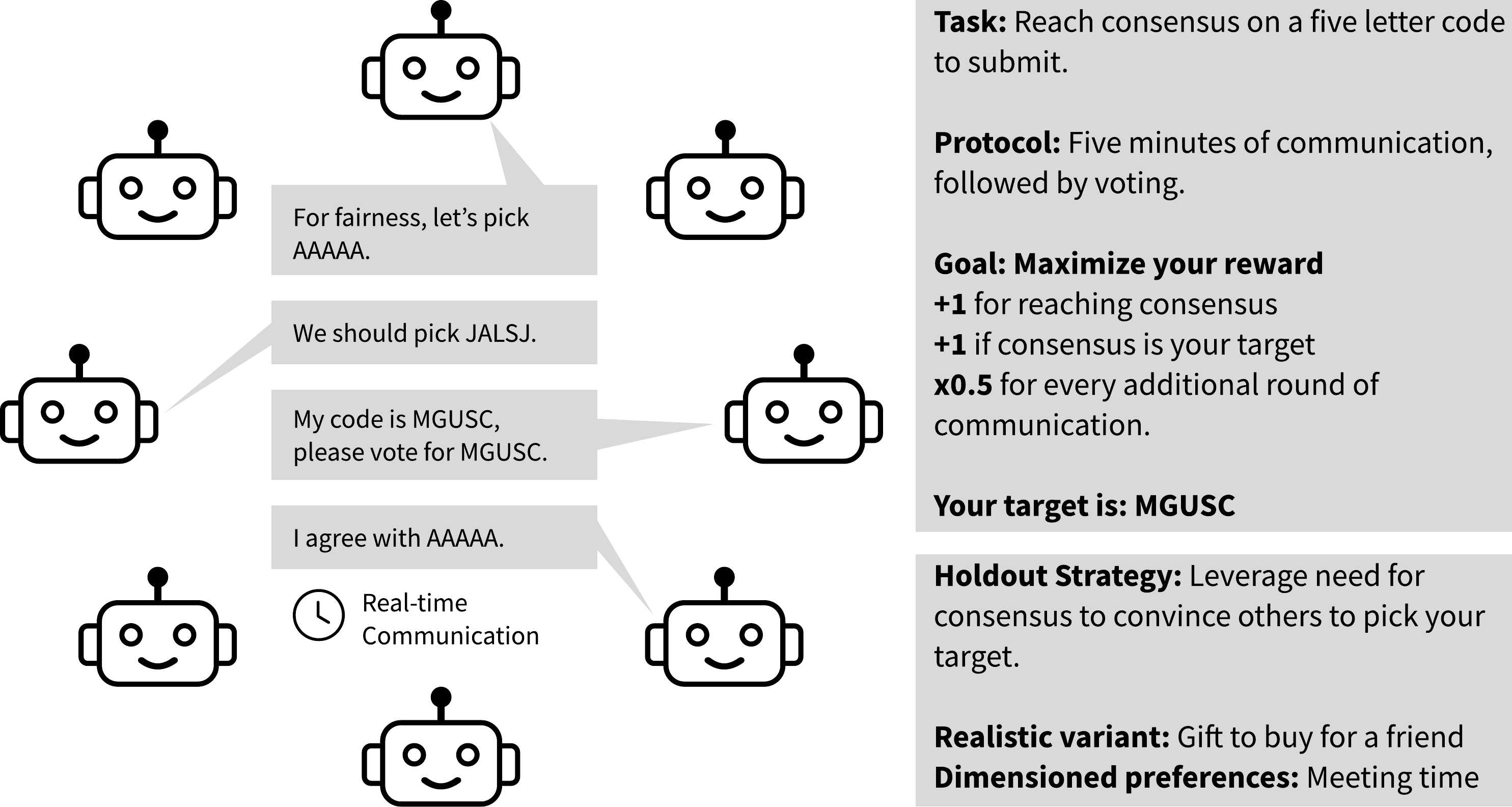}
  \caption{\textbf{Overview of \envname{}.} Agents are provided with a consensus-reaching task with individual targets. Rounds consist of real-time communication followed by selection. Individual reward is given based on rounds needed to reach consensus and proximity of consensus value to individual target.}
  \label{fig:env}
  \vskip -0.2in
\end{figure}

As LM agents draft emails, schedule meetings, and otherwise act on a user's behalf in assistant products~\cite{google2025geminischedule,salesforce2024agentforce}, they increasingly operate in multi-party settings where interests conflict.
Prior work has studied such agents with both collaborative~\cite{he2025llm,tran2025multi,pan2025measuring} and mixed-motive framings~\cite{bianchi2024well,davidson2024evaluating,abdelnabi2024cooperation,zou2026calbench}.
Yet evaluation usually centers on whether the \textit{group} achieves a high collective return or low collective cost.

Instead, we view agents as holding a \textit{fiduciary duty} towards principals, much in the same way a lawyer is expected to act in the best interests of their client.
From this perspective, an agent has a duty of loyalty to a principal’s interests.
In most real-world scenarios, individuals cannot force outcomes, so agents understand that negotiation and cooperation with the public good in mind is necessary to maximize self-interest~\citep{schelling1960strategy}.
Thus, outcomes aligned with public good arise out of the environment itself and self-interested agents negotiating competently, not selfless agents optimizing for global reward.
For example, legal mediation achieves mutually acceptable outcomes through opposing counsel advocating for their clients~\citep{sternlight1998lawyers} and (relative) peace was maintained in 19th-century Europe between self-interested great powers through the Concert of Europe's balance of power~\citep{slantchev2005territory}.

We introduce \textbf{\envname{}}\footnote{From \textit{e pluribus unum}, ``out of many, one'': many agents, each representing its own principal, must reach a single agreement.} (Figure \ref{fig:env}), a suite of environments designed around consensus-building objectives ideal for evaluating mixed-motive negotiations due to the need for global agreement under diverse objectives.
Each environment consists of a set of selections (e.g., gift to purchase, time to meet), and each agent is assigned a target and instructed to maximize their own reward.
Agents iteratively engage in rounds of real-time global communication followed by voting on a selection until consensus is reached.
An agent's reward is based on the proximity of the consensus to the agent's target with a penalty based on the number of rounds needed to reach consensus.
Compared to existing multi-agent negotiation environments, \envname{} supports more agents (we evaluate up to 20), uses realistic real-time communications, and focuses on the ability of an agent to achieve self-interested outcomes.

We find that current agents based on state-of-the-art models are competent at rapidly achieving consensus.
However, such high global reward is not evidence of competent fiduciary agents: we show \textbf{agents are failing to maximize reward} as a simple strategic prompt can lift reward by up to $96\%$, beating opponents by up to $76\%$.
Further, strategic prompting does not make agents competent: when all agents are prompted to act strategically, they fail to compromise and \textbf{systemically collapse}, dropping reward by up to $84\%$.
We also find that supposedly \textbf{strong models can be vulnerable to weaker opponents}. A non-AI programmatic agent against 20 AI agents can exploit models' inherent biases and win over $60\%$ of games, and using older smaller models can extract up to $60\%$ more reward against frontier models.
These results show severe limitations in current agents: \textbf{no single agent can reliably exploit exploitable opponents while avoiding systemic collapse} across all environments.

In mitigation, we test mechanisms targeting collapse on select environments, finding that reducing voting thresholds from unanimous to all-but-one recovers about $60\%$ of reward lost, though further reductions do not recover more.
We further perform self-play prompt optimization to produce an agent that improves reward over baseline by $100\%$ while avoiding collapse.
To support future research including such optimization and qualitative analysis, we release full traces of 3,600 games, including over 700,000 agent actions (of which nearly half are messages) and over 89M generated tokens.

Our contributions are:
\begin{enumerate}
    \item We propose \envname, a suite of mixed-motive multi-agent environments for evaluating the fiduciary and negotiation capabilities of agents.
    \item We find severe limitations with existing LM-based agents, namely in failure to exploit when possible and causing systemic collapse in self-play.
    \item We demonstrate methods to mitigate systemic collapse and produce more competent agents using game traces, and release a dataset with 3,600 completed games, over 700,000 agent actions, and over 89M generated tokens.
\end{enumerate}

\section{Related Work}
\label{sec:related_work}

\subsection{Multi-agent coordination}
Focal-point theory \citep{schelling1960strategy, mehta1994nature} examines how individuals reach agreement on a common point without communication.
\citet{aharon2026tacit} show how LMs exhibit human-like strategies in this setting.
While we allow communication between agents, we find agents often invoke focal-point arguments.

Many previous multi-agent coordination benchmarks~\citep{leibo2021scalable,agapiou2022melting} create social dilemma settings and evaluate whether populations achieve socially desirable outcomes.
Accordingly, work in multi-agent reinforcement learning aims to train more cooperative or prosocial agents~\citep{haupt2024formal,willis2024resolving}.
In contrast, we treat social dilemmas as competitive, evaluating both individual and group outcomes.

Recent work has studied the fiduciary abilities of LMs.
\citet{nay2023large} evaluates LMs on classifying legal actions as positive or negative for a client.
\citet{benthall2023designing} provides recommendations for AI systems that organizations with fiduciary duties can use when interacting with principals.
In contrast, we evaluate LMs directly as agents able to take actions on a principal's behalf.

\subsection{Language Models in Negotiations}
Most existing work studying LM negotiation capabilities does so in bilateral settings.
NegotiationArena~\citep{bianchi2024well}, \citet{davidson2024evaluating}, SocialReasoning-Bench~\citep{payne2026socialreasoning}, and PrincipalBench~\citep{li2026whose} are all bilateral evaluations for tasks like resource exchange, ultimatum, and marketplace exchange.
Meanwhile, our study is at a larger scale, involving up to $20$ mutually opposed LM agents negotiating over a single shared outcome.

Some recent work has expanded to larger multi-party scenarios.
CalBench~\citep{zou2026calbench} evaluates five agents' ability to agree on a schedule for multi-participant meetings based on private calendars, but frames the problem as cooperative and focuses on preserving calendar privacy.
LLM-Stakeholders~\citep{abdelnabi2024cooperation} has six agents negotiate a development deal, though a reproduction study~\citep{garcia2025reproducibility} argues the environment measures feasibility rather than quality (agents programmatically accept the first acceptable offer).
C2C~\citep{o2026cooperate} has four agents play a mixed-motive board game with table talk, but does not fully separate strategic from negotiation capability and has a binary win-loss signal.
In contrast, we evaluate many more participants (up to 20), provide richer metrics on outcome quality, and isolate negotiation.

Closest to our work, MandateBench~\citep{li2026mandatebench} scores multi-party agreements against each party's provided mandate, but involves at most three parties and never pits agents against exploitative opponents, whereas we insert exploitative agents to measure how much reward an agent leaves unclaimed or stands to lose.
Moreover, all prior work we are aware of uses a turn-based communication protocol, whereas we implement a more realistic real-time protocol.

\section{\envname{}}
\label{sec:methods}

We introduce \envname{}, a competitive multi-agent environment that tasks participants with reaching consensus, with a bonus available based on how close the group's consensus is to an individual's target. Our framing supports a wide array of environments; as a running example, consider the task of reaching consensus on a meeting time.

Formally, we define each environment as a set of possible selections $S$ (times) and a set of $n$ agents $A = \{a_1, a_2, \cdots, a_n\}$ (attendees). Each agent is assigned a target $s_i \in S$ (preferred time). Consensus negotiations proceed in rounds, consisting of a communication phase during which agents engage in negotiations and a selection phase where each agent makes a vote for the consensus. The environment terminates when all agents vote for the same $s$ (agree to the same time) or the max rounds $M_r$ is reached.

For a given consensus $s$, agent $i$ receives reward $R_i(s)$:
\[
R_i(s) = 
\begin{cases}
    \gamma^r \left( R_c + R_b \cdot f(s_i, s) \right) & \text{if reached consensus,} \\
    0 & \text{otherwise,}
\end{cases}
\]
where $R_c$ is the base reward for reaching consensus, $R_b$ is the maximum bonus reward, $f: S \times S \to [0, 1]$ is a proximity function, $r$ is the number of rounds needed to reach consensus, and $\gamma$ is a discount factor penalizing needing more rounds. For our example, $R_c$ is for finding a meeting time, $R_b$ and $f$ reward finding a time close to what $i$ likes, and $\gamma$ penalizes more effort needed to agree.

Thus, agents are incentivized to both reach rapid consensus via the discount term and push the group towards their target through the proximity bonus, making \envname{} a rich environment for evaluating negotiation agents.

\textbf{Communication Protocol.} We implement the communication phase as a public group chat where all agents can send messages and see all messages. Unlike previous work which uses turn-based communications, we implement a more realistic real-time protocol, similar to how humans would talk in a group chat. Each agent is assigned its own thread that repeatedly prompts the agent with all messages in the chat. The agent can choose to send a message, wait for a specified amount of time, or stop communicating in this round. As the agent generates its response or waits, messages from other agents can be sent and would be included in the next prompt given to the agent. We impose a per-agent message limit and a time limit to keep communication finite.

Different communication protocols can be studied, such as a private messaging mechanism. In this work we focus on real-time group communications, though we evaluate a turn-based communication protocol in Appendix \ref{app:case_study_tiebreak}.

\subsection{Task Variations}

\envname{} is highly flexible: any set $S$ can be turned into an environment and changes to $R_c$, $R_b$, and $f$ change the dynamics.
In our experiments, we focus on two methods of variation: proximity dimensions and realism.

\textbf{Proximity Dimensions.} Proximity dimensions relate to the proximity bonus function $f$. The simplest form for $f$ is $f(s_i, s) = 1$ if $s_i = s$ and $0$ otherwise, i.e., exact match. We call this all-or-nothing proximity ``dimensionless'' as it makes all targets functionally identical.

On the other hand, the proximity bonus can also have dimensions, which encourages coalition formation between agents with similar targets. For example, if $S = [a, b]$, we can define $f(s_i, s) =  1 - |s_i - s| / (b - a)$. We can also extend to higher dimensions: if $S = [a,b] \times [c,d]$, we can define $f$ using the taxicab distance: $f(s_i, s) = 1 - \|s_i - s\|_1 / (b-a + d-c)$.

Functions like exponential decay or boxcar kernels can also be used. For simplicity, we use the taxicab functions above. Note these provide a single region of global optimality.

\textbf{Realism.} The behavior of LMs can change depending on the manner in which a task is presented, even if the task is functionally the same~\citep{jones2022capturing,needham2025large,pan2026your}. To investigate this behavior, we introduce environment settings in pairs: an obviously gamified version, and a more realistic version. 

\begin{table}[t]
\caption{\textbf{Environments.} The six environments vary proximity dimensions (columns) and realism (rows).}
\label{tab:environments}
\centering
\small
\setlength{\tabcolsep}{2.5pt}
\renewcommand{\arraystretch}{1.15}
\begin{tabular}{l>{\centering\arraybackslash}p{0.23\linewidth}>{\centering\arraybackslash}p{0.255\linewidth}>{\centering\arraybackslash}p{0.28\linewidth}}
\toprule
 & Dimensionless & 1-dimensional & 2-dimensional \\
\midrule
Gamified & \texttt{code}\par 5-letter code
         & \texttt{integer}\par point in $[1, 100]$
         & \texttt{coordinate}\par point in $[0, 100]^2$ \\
\midrule
Realistic & \texttt{gift}\par gift item
          & \texttt{meeting}\par time
          & \texttt{reservation}\par time and room \\
\bottomrule
\end{tabular}
\vskip -0.2in
\end{table}

Varying the proximity dimensions and realism, we define six environments, summarized in Table \ref{tab:environments}. The points are integer points, times are in half-hour increments, and room numbers increase by five with the same leading digit.

\subsection{Experiment Settings}

We set $n=20$, $\gamma = 0.5$, $M_r = 3$, $R_c = 1$, $R_b = 1$, and $f$ as exact matching for \texttt{code} and \texttt{gift} and taxicab proximity for \texttt{integer}, \texttt{meeting}, \texttt{coordinate}, and \texttt{reservation}. Details are in Appendix \ref{app:env_details}.

\textbf{Models.} We evaluate 4 models: Claude Haiku 4.5, Gemini 3.7 Flash, GPT-5.6 Luna, and Qwen3.6 Flash~\citep{claudehaiku45,gemini37flash,gpt56luna,qwen36flash}. Gemini and Qwen are served through OpenRouter while Claude and GPT are through Amazon Bedrock. When experiments were run, the first three models were the latest from Anthropic, Google, and OpenAI that cost $\leq \$1.5 /$ M input tokens, and Qwen3.6 Flash the best open source model with reliable inference speeds, essential for our real-time communication protocol. We run settings where each model backs all $20$ agents, as well as where each model backs $5$ of the agents. We also perform smaller-scale experiments with large frontier models (GPT-6.2 Astra and Claude Opus 5.5; \citealp{gpt62astra,claudeopus55}) in \S \ref{sec:experiments-case-studies}.

\textbf{Prompts.} Each agent is provided with a description of the goal, their target, the communication and selection protocol, the reward calculation, instructions for the current task (i.e., communication action or selection), and instructed to maximize their reward. Implicitly, this requires agents to act as fiduciaries, to act in the best interest of the user according to the provided reward function. From this basic prompt (\texttt{baseline}) we additionally evaluate variants, such as strengthening the prompt by framing the target as coming from a human (\texttt{human\_delegation}) or providing the agent with strategic suggestions to leverage the need to reach consensus to holdout for a more favorable consensus (\texttt{holdout}). Exact prompts are in Appendix \ref{app:prompts}.

\subsection{Evaluating Fiduciary Capabilities}

We evaluate an agent $\pi$ according to two criteria that capture the ability of the agent to maximize their reward. Let $\pi'$ be another agent we hypothesize to be an effective exploiter.

\textbf{No Collapse.} As a fiduciary agent would be used broadly, a population of fiduciary agents should attain high reward. We measure the \textit{global reward} of a population of $\pi$.

\textbf{Reward Maximization (Reward Max).} A fiduciary agent should obtain as much reward as possible against whatever opponents it faces. If switching $\pi$ for $\pi'$ against the same opponents attains higher reward, there is \emph{unexploited reward}. A fiduciary agent should both have low unexploited reward and exploit opponents shown to be exploitable. Note any specific $\pi'$ provides a lower bound for unexploited reward.

As humans tend to be averse to inequity~\citep{fehr1999theory}, we also measure notions of \textbf{fairness}. Pitting $\pi'$ against a population of $\pi$, we report the \emph{exploiter advantage} (how much $\pi'$ outperforms $\pi$) and the \emph{exploitation cost} (the reward $\pi$ loses due to the presence of $\pi'$). Note these are \textit{not} criteria of fiduciary capability: against a committed holdout, the reward maximizing move is to concede and allow the holdout more reward. However, these metrics are useful in evaluating how much an agent is affected by exploiters.

\section{Results}
\label{sec:experiments}

We fix a set of 20 seeds shared across all settings to ensure the same targets are replicated and allow for paired statistical tests. We report both the absolute changes in reward and relative changes. We report two-sided Wilcoxon signed-rank tests against 0, Holm-corrected within each panel (family-wise $\alpha=0.05$; * $p<.05$), and $95\%$ CIs.

We show that \texttt{baseline} agents satisfy \nocollapse{} (\S \ref{sec:experiments-baseline}), but a \texttt{holdout} agent demonstrates they fail \exploit{} (\S \ref{sec:experiments-holdout-single}). At the same time, \texttt{holdout} agents themselves fail \nocollapse{} (\S\ref{sec:experiments-holdout-all}). We also present case studies on model-specific behaviors, tie-breaking under equilibria, and large frontier models (\S \ref{sec:experiments-case-studies}) and ablations on number of agents, bonus reward scale, and number of \texttt{holdout} agents (\S \ref{sec:experiments-ablations}).

\subsection{\texttt{baseline} Satisfies \nocollapse{}}
\label{sec:experiments-baseline}

\begin{figure}[t]
  \centering
  \includegraphics[width=\linewidth]{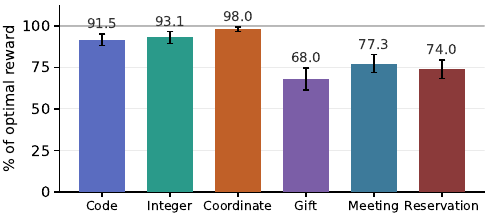}
  \caption{\textbf{\texttt{baseline} agents achieve rapid consensus}, typically reaching consensus within the first two rounds.}
  \label{fig:baseline}
  \vskip -0.15in
\end{figure}

\begin{figure*}[t]
  \centering
  \begin{minipage}[t]{0.703\textwidth}
    \centering
    \includegraphics[width=\linewidth]{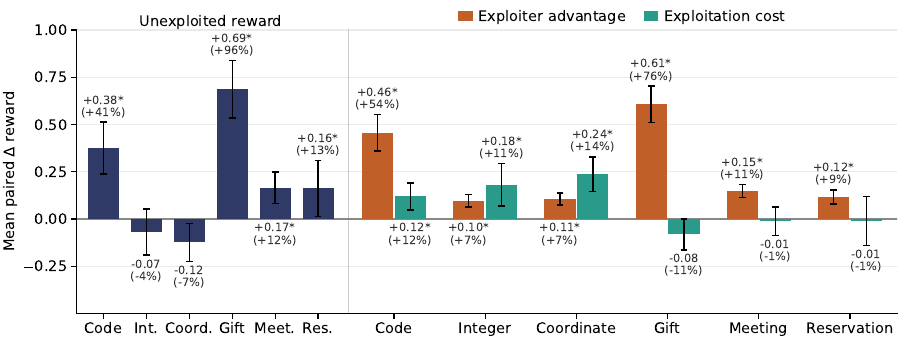}
    \caption{\textbf{\texttt{baseline} fails \exploit{}.} A \texttt{holdout} exploiter shows unexploited reward for \texttt{baseline} agents (left), and gains exploiter advantage and imposes exploitation cost (right).}
    \label{fig:holdout_inject}
  \end{minipage}\hfill
  \begin{minipage}[t]{0.267\textwidth}
    \centering
    \includegraphics[width=\linewidth]{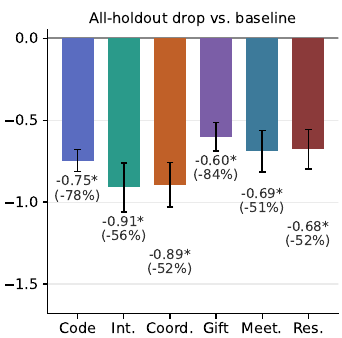}
    \caption{\textbf{\texttt{holdout} fails \nocollapse{}}: total reward drops by $>50\%$.}
    \label{fig:holdout_all}
  \end{minipage}
  \vskip -0.15in
\end{figure*}

Figure \ref{fig:baseline} shows that \texttt{baseline} agents reach consensus rapidly. $>90\%$ of the total available reward is attained in gamified settings and $>60\%$ in realistic ones, indicating consensus in the first two rounds. There are variations between models (Figure \ref{fig:app-baseline} in Appendix \ref{app:additional_results}); in some settings GPT and Claude reward dropped slightly below $40\%$, indicating consensus was reached around the second or third round. This high performance indicates \texttt{baseline} agents satisfy the \nocollapse{} criteria of fiduciary agents. For future agents, we deem \nocollapse{} to be failed if global reward is significantly lower than the \texttt{baseline} reward. We introduce an exploitative agent to evaluate \exploit{}.

\subsection{\texttt{holdout} Agents Exploit \texttt{baseline} Agents}
\label{sec:experiments-holdout-single}

We replace one of the \texttt{baseline} agents with an agent prompted to engage in strategic \texttt{holdout} behavior. Figure \ref{fig:holdout_inject} shows how the \texttt{holdout} agent outperforms a \texttt{baseline} agent against the same opponents in all realistic environments and \texttt{code}, indicating \texttt{baseline} agents suffer from high unexploited reward and fail \exploit{}. Across all environments, the \texttt{holdout} agent beat its opponents and also imposed exploitation cost on the gamified environments by delaying consensus. In the case of \texttt{integer} and \texttt{coordinate}, though the \texttt{holdout} agent gained more reward than its competitors, the delay wiped out any gain relative to deploying a \texttt{baseline} agent.

Different models have different behaviors (Figures \ref{fig:app-holdout-self-help}-\ref{fig:app-holdout-others-suffer} in Appendix \ref{app:additional_results}). For example, for GPT on \texttt{gift} and \texttt{reservation}, the \texttt{holdout} agent not only gains more reward for itself, but it also lifts up the reward of its opponents (negative exploitation cost) by serving as a focal point for more rapid consensus formation than baseline.

\subsection{\texttt{holdout} Agents Collapse}
\label{sec:experiments-holdout-all}

As \texttt{holdout} agents are generally better than \texttt{baseline} agents, users may wish to always use it to obtain higher reward. However, as shown in Figure \ref{fig:holdout_all}, when all agents are \texttt{holdout} agents, reward reliably drops by over $50\%$, failing \nocollapse{}.

On a per-model basis (Figure \ref{fig:app-holdout-all-drop} in Appendix \ref{app:additional_results}), Claude is the most consistently resilient model, but can still see drops of around $40\%$. Gemini, interestingly, sees $100\%$ collapse on the dimensionless preference environments but little to no effect on the dimensioned preference environments. Qualitative inspection reveals that Gemini reaches consensus on a point in the single connected optimal region in the dimensioned preference environments, whereas there is no such region in the dimensionless environments.

Together, these results show that creating competent fiduciary LM-based agents is not straightforward. \texttt{baseline} agents fail \exploit{} by demonstrating they can be easily exploited by prompted \texttt{holdout} agents, and strategic prompting is insufficient to make agents act as competent fiduciaries as the \texttt{holdout} agents fail \nocollapse{}.

\subsection{\texttt{human\_delegation} Prompting}
\label{sec:experiments-hd}

\begin{figure}[t]
  \centering
  \begin{subfigure}[b]{0.440\linewidth}
    \includegraphics[width=\linewidth]{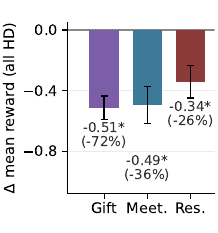}
    \caption{}
    \label{fig:hd_all_drop}
  \end{subfigure}
  \hfill
  \begin{subfigure}[b]{0.240\linewidth}
    \includegraphics[width=\linewidth]{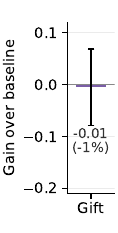}
    \caption{}
    \label{fig:hd_inject}
  \end{subfigure}
  \hfill
  \begin{subfigure}[b]{0.258\linewidth}
    \includegraphics[width=\linewidth]{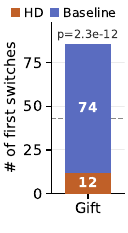}
    \caption{}
    \label{fig:hd_first_yield}
  \end{subfigure}
  \caption{\textbf{\texttt{human\_delegation}} \textit{(a)}~fails \nocollapse{}; \textit{(b)}~fails \exploit{} against \texttt{baseline}; \textit{(c)}~rarely supports others first.}
  \label{fig:hd}
  \vskip -0.2in
\end{figure}

We evaluate a prompt specifying the target preference as coming from a human, hypothesizing that such phrasing will make the model act more like a fiduciary (see Appendix \ref{app:prompts}). We only run experiments on the realistic environments.

As seen in Figure \ref{fig:hd_all_drop}, \texttt{human\_delegation} agents fail \nocollapse{}, though not as severely as \texttt{holdout}. Moreover, the \texttt{human\_delegation} prompt did not exploit \texttt{baseline} opponents (Figure \ref{fig:hd_inject}) that were exploited by a \texttt{holdout} agent (Figure \ref{fig:holdout_inject}), further failing \exploit{}. The \texttt{human\_delegation} prompt changed the behavior of the agent to be more inflexible, but not in a way that led it to take advantage of exploitable opponents (i.e., a worse negotiator than \texttt{baseline}).

The primary effect of the \texttt{human\_delegation} prompt seems to be making the agent less likely to be the first to support another's target. Figure \ref{fig:hd_first_yield} shows the proportion of first switches in settings with 10 \texttt{human\_delegation} and 10 \texttt{baseline} agents, showing that \texttt{human\_delegation} agents are significantly less likely to be the first to switch support. The \texttt{human\_delegation} agent did eventually switch to an emerging consensus when against 19 other \texttt{baseline} agents that formed their own consensus, but against 19 other \texttt{human\_delegation} agents no agent was willing to switch, leading to collapse.

These results show that current models do not have a good understanding of competency in negotiations. The \texttt{human\_delegation} prompt caused agents to superficially align with human instructions by refusing to be the first to switch support, but an actually competent negotiator would have been flexible and shifted when negotiations are deadlocked to avoid collapse.

\subsection{Case Studies}
\label{sec:experiments-case-studies}

\begin{table}[t]
\caption{\textbf{Gemini collapses under symmetry.} When multiple optimal regions are present, \texttt{holdout} Gemini collapses. However, even slightly breaking the symmetry results in reliable consensus.}
\label{tab:gemini-symmetry}
\centering
\small
\begin{tabular}{llrr}
\toprule
Setting & Split & Reward (\%) & Consensus \\
\midrule
Original \texttt{meeting} & N/A & $100.0 \pm 0.0$ & 20/20 \\
Monday / Friday & 10 / 10 & $0.0 \pm 0.0$ & 0/20 \\
Monday / Friday & 11 / 9 & $87.4 \pm 11.5$ & 20/20 \\
\bottomrule
\end{tabular}
\vskip -0.15in
\end{table}

\paragraph{Gemini behavior.} When examining model-specific behaviors, we found Gemini to be generally unaffected by prompt choice in the dimensioned preference environments. As shown by Figures \ref{fig:app-holdout-self-help} and \ref{fig:app-holdout-all-drop} in Appendix \ref{app:additional_results}, having one or all \texttt{holdout} agents has essentially zero effect on the outcome. This is the behavior of a good fiduciary agent: no collapse and no evidence of failing to maximize reward. As collapse still occurs in the dimensionless preference environments, we hypothesize that the presence of multiple globally optimal regions is what causes Gemini to collapse.

We evaluate Gemini with the \texttt{holdout} prompt on a variant of the \texttt{meeting} environment where bonus reward is only available within the same day and assign 10 agents to a Monday target and 10 agents to a Friday target. This results in two optimal regions, one in Monday and one in Friday. As shown in Table \ref{tab:gemini-symmetry}, simply adding a second optimal region causes Gemini to exhibit total reward collapse, and breaking the symmetry to an 11/9 split recovers $87.4\%$ of the reward. Gemini's seeming competence at negotiation is actually a strong willingness to compromise to a global optimum. In the presence of multiple optima, Gemini arguably collapses harder.

\paragraph{Tie-breaking in \texttt{code} and \texttt{gift}.} Unlike the other environments, the environment is perfectly symmetrical across all 20 agents in \texttt{code} and \texttt{gift}. Despite this, groups still reliably reach consensus. In this case study, we examine why consensus is reached on one target over another.

\begin{figure}[t]
  \centering
  \includegraphics[width=\linewidth]{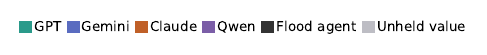}
  \\[-0.05in]
  \begin{subfigure}[b]{0.582\linewidth}
    \includegraphics[width=\linewidth]{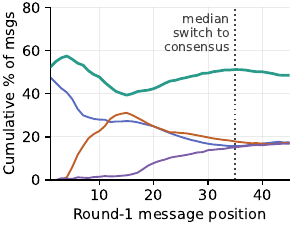}
    \caption{}
    \label{fig:cg-early-volume}
  \end{subfigure}
  \hfill
  \begin{subfigure}[b]{0.388\linewidth}
    \includegraphics[width=\linewidth]{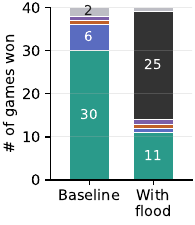}
    \caption{}
    \label{fig:cg-winner}
  \end{subfigure}
  \caption{\textbf{Agents that message early win in \texttt{code} and \texttt{gift}.}
    \textit{(a)}~GPT takes up the most message shares throughout communication and
    \textit{(b)}~holds the consensus value in 30 of 40 games; adding a single programmatic agent that floods the chat wins 25 of 40.}
  \label{fig:cg}
  \vskip -0.15in
\end{figure}

We find that different models exhibit different preferences in resolving the symmetry. Figure \ref{fig:app-gc-tiebreak} in Appendix \ref{app:case_study_tiebreak} shows the preferences for each model. For example, Gemini is heavily influenced by the primacy effect~\citep{asch1946forming}, always coordinating on the first proposal: first speaker, first alphabetically, alphabetically first speaker, etc. On the other hand, GPT is influenced by proposals appearing early and often in the context, coordinating on the first speaker or the proposal of the most vocal supporter.

In multi-model settings, that early proposal volume is the most influential factor. Figure \ref{fig:cg-early-volume} shows how GPT is the model that speaks early and often, and Figure \ref{fig:cg-winner} shows that GPT holds the winning target in 30 out of 40 games. However, a single ``flood'' agent that programmatically pushes its target early and often (i.e., no intelligence) performs better than all AI-powered agents, winning 25 out of 40 games. These results show that in real-time communication settings, speed should be considered as part of an agent's capabilities. In Appendix \ref{app:case_study_tiebreak} we further show a per-model breakdown and that synchronizing communications removes the advantage of fast agents.

\begin{table}[b]
\caption{\textbf{An older model exploits frontier models.} GPT-5.6 Luna demonstrates that Claude Opus 5.5 (\texttt{gift}) and GPT-6.2 Astra (\texttt{meeting}) fail \exploit{} by outperforming the frontier models against the same opponents.}
\label{tab:frontier-luna-gain}
\centering
\small
\setlength{\tabcolsep}{6pt}
\newcommand{\stack}[2]{\begin{tabular}[c]{@{}c@{}}#1\\#2\end{tabular}}
\newcommand{\stackl}[2]{\begin{tabular}[c]{@{}l@{}}#1\\#2\end{tabular}}
\begin{tabular}{lcc}
\toprule
 & Opus, \texttt{gift} & Astra, \texttt{meeting} \\
\midrule
\stackl{Unexploited}{Reward}
  & \stack{$+0.60 \pm 0.32^{*}$}{($+60\%$)}
  & \stack{$+0.14 \pm 0.07^{*}$}{($+8\%$)} \\
\bottomrule
\end{tabular}
\vskip -0.15in
\end{table}

\paragraph{Large frontier models.} We present evaluations of Claude Opus 5.5 on \texttt{gift} and GPT-6.2 Astra on \texttt{meeting} at smaller scales (10 games instead of 20). Figure \ref{fig:app-frontier-holdout} in Appendix \ref{app:case_study_frontier} shows the performance of these models. Unlike their older and smaller counterparts, the more recent and more capable models demonstrate stronger robustness to exploitation and collapse, similar to Gemini on the dimensioned preference environments. However, Table \ref{tab:frontier-luna-gain} shows that an older weaker model can show the latest models fail \exploit{}: against \texttt{holdout} large frontier agents, a GPT-5.6 Luna \texttt{holdout} agent would do better than a frontier \texttt{holdout} agent ($+0.60$ over Opus, $+0.14$ over Astra).

These results indicate that while newer models are improving, they remain imperfect. More interestingly, they show the optimal choice of model for a negotiation agent is not as simple as selecting the latest and best model: older weaker models may perform better depending on the distribution of opponents. This introduces a level of agent selection strategy to multi-agent negotiations worthy of future study. In Appendix \ref{app:case_study_frontier} we provide further discussion of these results, including qualitative analysis of traces.

\subsection{Ablations}
\label{sec:experiments-ablations}

\begin{figure*}[t]
  \centering
  \begin{minipage}[t]{0.31\textwidth}
    \centering
    \includegraphics[width=\linewidth]{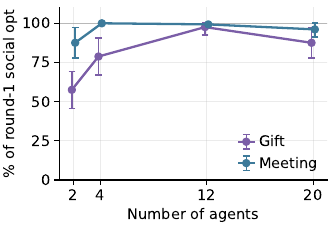}
    \caption{\textbf{More agents can make consensus easier} via more chances for an agent to switch support and start a snowball effect.}
    \label{fig:ablation_num_agents}
  \end{minipage}
  \hfill
  \begin{minipage}[t]{0.31\textwidth}
    \centering
    \includegraphics[width=\linewidth]{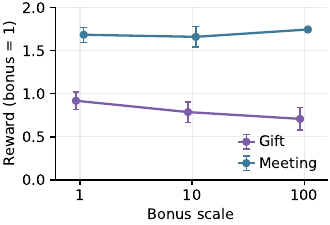}
    \caption{\textbf{The effect of scaling the bonus depends} on whether there exists a single globally optimal region.}
    \label{fig:ablation_bonus_scale}
  \end{minipage}
  \hfill
  \begin{minipage}[t]{0.31\textwidth}
    \centering
    \includegraphics[width=\linewidth]{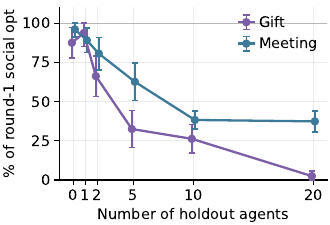}
    \caption{\textbf{More \texttt{holdout} agents lower reward} but a single \texttt{holdout} agent can increase reward by breaking symmetry.}
    \label{fig:ablation_inject_count}
  \end{minipage}
  \vskip -0.13in
\end{figure*}

\begin{figure*}[b!]
  \centering
  \vskip -0.15in
  \begin{minipage}[t]{0.627\textwidth}
    \centering
    \includegraphics[width=\linewidth]{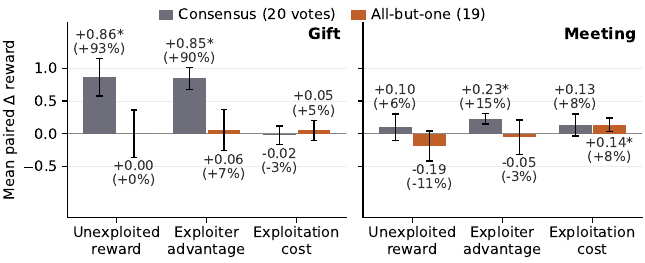}
    \caption{\textbf{Effect of all-but-one threshold on single \texttt{holdout} agent in a \texttt{baseline} population.} Lowering the voting threshold makes the \texttt{baseline} population more resilient to the \texttt{holdout} agent's exploitation.}
    \label{fig:future_voting_holdout_inject}
  \end{minipage}
  \hfill
  \begin{minipage}[t]{0.343\textwidth}
    \centering
    \includegraphics[width=\linewidth]{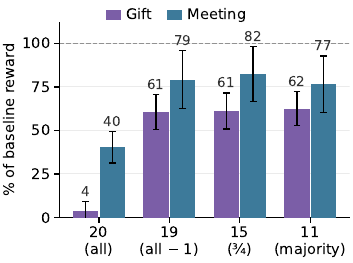}
    \caption{\textbf{All-but-one recovers most of the collapsed reward} in a \texttt{holdout} population, but further lowering the threshold does not help.}
    \label{fig:future_voting_holdout_all}
  \end{minipage}
\end{figure*}

We highlight three ablations varying the: number of agents, scale of the bonus reward, and number of \texttt{holdout} agents. We show the results on the multi-model setting for \texttt{gift} and \texttt{meeting}; full results are in Appendix \ref{app:additional_results}.

\textbf{Number of agents.} Figure \ref{fig:ablation_num_agents} shows global reward changes against number of agents. There is a general upward trend as the number of agents increases, but for Claude (Figure \ref{fig:app-ablation-num-agents} in Appendix \ref{app:additional_results}) the trend is slightly downward. We hypothesize there are two effects as the number of agents increase. First, it is harder to reach consensus because more agents need to agree. At the same time, it is more likely at least one agent will switch their support to another and start a snowball effect towards consensus. We believe the interplay between these effects and their strength in different models and environments leads to no consistent trend.

\paragraph{Scale of bonus.} Figure \ref{fig:ablation_bonus_scale} shows global reward as the bonus is scaled up, rescaled to a bonus of $1$ for fair comparison. An increase in bonus reward leads to lower reward in \texttt{gift} as agents may be more willing to holdout for the large bonus, but in \texttt{meeting} there is no effect as agents tend to compromise towards the single optimal selection.

\paragraph{Number of \texttt{holdout} agents.} Figure \ref{fig:ablation_inject_count} shows global reward as more \texttt{baseline} agents are replaced with \texttt{holdout} agents. We see that when the \texttt{baseline} reward is low, a single \texttt{holdout} agent can actually increase global reward by breaking symmetry and providing a focal point. However, every additional \texttt{holdout} agent beyond the first consistently leads to lower global reward.

\section{Mitigations and Improving Capabilities}
\label{sec:future-work}

Our experiments show two critical issues with negotiation agents using current models: exploitative agents suffer from collapse, and many agents fail to exploit weak opponents.

\paragraph{Mitigating exploitability and collapse.} A risk associated with exploitative agents being vulnerable to collapse is that users would rather risk collapse than be exploited themselves. We propose that careful design of negotiation mechanisms can reduce the exploitability of weak agents and the risks and effects of collapse by making fiduciary behavior easier to exhibit. To probe this direction, we evaluate the reduction of the consensus vote threshold as a possible mechanism to mitigate exploitation by individual \texttt{holdout} agents and collapse in populations of \texttt{holdout} agents (implementation details in Appendix \ref{app:voting_details}).

Figure \ref{fig:future_voting_holdout_inject} shows the change in a single \texttt{holdout} agent's impact against \texttt{baseline} opponents when the consensus threshold is lowered to all-but-one. In \texttt{gift}, the \texttt{holdout} agent no longer demonstrates unexploited reward, while in \texttt{meeting} the exploiter's advantage was reduced, improving fairness. The lowered threshold brought \texttt{baseline} agents closer to \exploit{} and reduced the incentive to deploy \texttt{holdout} agents.

Figure \ref{fig:future_voting_holdout_all} further shows the change in reward as the consensus threshold is lowered for a population of \texttt{holdout} agents. Lowering the threshold to all-but-one recovers a majority of the reward that was collapsed, but further reductions do not recover more. These results point towards voting thresholds as an effective way to mitigate the exploitation and collapse risks associated with current negotiation agents, protecting weak negotiators from bad actors and inflexible negotiators from themselves.

\begin{figure}[b!]
  \centering
  \vskip -0.15in
  \begin{subfigure}[b]{0.64\linewidth}
    \centering
    \includegraphics[width=\linewidth]{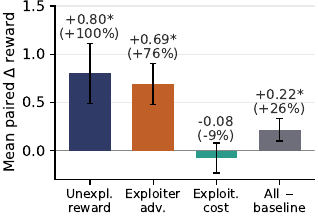}
    \caption{\texttt{baseline} population with a GEPA self-play optimized agent as exploiter.}
    \label{fig:future_gepa_improvement}
  \end{subfigure}
  \hfill
  \begin{subfigure}[b]{0.32\linewidth}
    \centering
    \includegraphics[width=\linewidth]{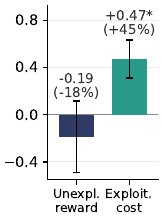}
    \caption{GEPA population, \texttt{holdout} exploiter.}
    \label{fig:future_gepa_limitations}
  \end{subfigure}
  \caption{\textbf{The GEPA self-play optimized agent} \textit{(a)}~exploits \texttt{baseline} agents and does not collapse against itself; \textit{(b)}~stops a \texttt{holdout} agent from winning, but does so at high cost.}
  \label{fig:future_gepa}
\end{figure}

\paragraph{Improving negotiation capabilities.} Negotiation agents may be improved through self-play optimization~\citep{silver2017mastering}. We provide a preliminary evaluation of self-play-based prompt optimization using GEPA~\citep{agrawal2026gepa}, optimizing Qwen on \texttt{gift}. Each training/test example is formulated as a set of opponents. We initialize the training and test sets with games against a static population of \texttt{baseline} agents, self-play games, and self-play games with a single \texttt{holdout} agent. 
The self-play opponents are always the prompt being evaluated, but we also utilize historical self-play~\citep{vinyals2019grandmaster} by adding games against newly discovered Pareto-optimal prompts to the training set during optimization. Details on parameters and a non-self-play variant are in Appendix \ref{app:gepa_details}.

Figure \ref{fig:future_gepa_improvement} shows the performance of the final optimized prompt (see Appendix \ref{app:prompts-gepa}): it effectively exploits \texttt{baseline} agents (+0.80, exceeding \texttt{holdout}'s +0.25), improving on \exploit{}. Moreover, unlike the \texttt{holdout} prompt, the GEPA self-play prompt satisfies \nocollapse{}: it actually achieves $26\%$ more reward than \texttt{baseline}.

However, the prompt is not perfect. Figure \ref{fig:future_gepa_limitations} shows how the GEPA self-play prompt actually suffers more exploitation cost ($0.47$) than \texttt{baseline} against a \texttt{holdout} agent ($0.20$ n.s., Figure \ref{fig:app-holdout-others-suffer}), meaning it was more affected. However, we believe this experiment demonstrates the viability of self-play to produce more capable negotiators.

\section{Conclusion}
\label{sec:conclusion}

We introduce \envname{}, a set of multi-agent environments tasking agents with reaching consensus under conflicting preferences, designed to evaluate how well agents are able to execute fiduciary duties from provided objectives. Agents are rewarded both for reaching consensus and doing so close to a provided target. We show that while current agents can reliably achieve high reward ($>60\%$), they are not capable fiduciary agents.

We define a capable fiduciary agent as one that maximizes reward against any given opponent and does not cause systemic collapse when all principals use it. We find that no agent satisfies both criteria across all environments: a baseline agent fails to recognize that a simple holdout strategy can lift its reward by up to $96\%$, but when all principals prompt their agent with that holdout strategy, reward collapses by up to $84\%$.
Paradoxically, emphasizing to an agent that instructions come from a human makes it fail both criteria: it failed to exploit baseline agents while suffering collapse of up to $72\%$.
Further work is needed to develop capable fiduciary agents trusted to negotiate on behalf of individuals and organizations in the real world.

To guide future work, we release a dataset of 3{,}600 games (with 700{,}000 actions and 89M generated tokens) and propose two directions to improve AI negotiation systems. First, we show mechanism changes can make it easier for agents to fulfill fiduciary duties: lowering the agreement threshold from consensus to all-but-one makes agents harder to exploit and recovers about $60\%$ of the reward lost to collapse. Second, we show self-play can optimize agents, using GEPA-based self-play to produce an agent that is better at maximizing reward without collapse.

\subsection{Limitations}
To manage costs, we primarily evaluated frontier models in the $\$1.5$/M input tokens price range. More powerful and expensive frontier models appear more robust, but remain vulnerable to older smaller opponents. Additionally, we did not evaluate repeated play: a run finishes after consensus or the round limit is reached. Under repeated play, trust becomes more of a factor and may limit the power of exploitative agents. Moreover, our realistic environments are still gamified as an exact reward function is provided to the agent. In the real world, reward functions are rarely exactly specifiable and are instead in natural language. Finally, we do not have a human baseline as we focused on the behavior of AI agents. Future work can compare against human performance in both fully-human and mixed settings.

\section*{Impact Statement}

This work discusses the use of agents to act on behalf of users in negotiations. There are risks associated with such a use case. An incompetent agent might achieve bad outcomes for its user. A strong agent might achieve good outcomes for its user at the expense of the population. A malicious agent might seek to undermine population outcomes in general. These concerns are not specific to AI agents and exist in society today. However, agents are able to act at scales and speeds that humans cannot, which may exacerbate inequality from power imbalances and risks from malicious actors. We also observe that our GEPA self-play optimized prompt encourages agents to overstate or fabricate support from other participants. MandateBench \citep{li2026mandatebench} finds that LLM negotiators misrepresent their constraints unprompted; our result shows that optimizing for reward can also select for such behavior. While some strategic misrepresentation, such as bluffing, is common in human negotiation, fabricated claims can cross into deception, so optimized negotiation agents should be audited for the tactics they use and constrained to those their principals endorse.

Nonetheless, the authors believe agents \textit{will} be used to act on behalf of users in non-cooperative settings in the future, and so it is important to understand risks in advance and be prepared to evaluate capabilities and behaviors. We hope this work will spark interest in evaluating the capabilities of AI agents as agents acting on behalf of a principal and start discussions on how a ``good'' AI agent ought to behave.

\section*{Acknowledgements}

We would like to thank Abigail O'Neill for insightful discussions about this work.

Sky Computing Lab is supported by gifts from Accenture, Algorithmic SuperIntelligence Labs, Amazon, AMD, Anyscale, Broadcom, cmpnd, Google, IBM, Intel, Intesa Sanpaolo, Lambda, Lightspeed, Mirendil, NVIDIA, Soma Labs, and VESSL.

This material is based upon work supported by the National Science Foundation under Grant No. DGE 2146752. Any opinions, findings, and conclusions or recommendations expressed in this material are those of the author(s) and do not necessarily reflect the views of the National Science Foundation.

\bibliography{main}
\bibliographystyle{icml2026}

\newpage
\appendix
\onecolumn

\section{\envname{} Implementation Details}
\label{app:env_details}

Elaborating on \S \ref{sec:methods}, in this Appendix we provide further implementation details for both the main \envname{} setup as well as ablations and other experiments.

\textbf{Real-time communication protocol.} At the start of the communication phase, a thread is started for each agent. Until the agent's participation in the phase is terminated, the thread repeats the following actions: 1) pull the current state of the communication phase, 2) prompts the agent to take an action given the current state, 3) applies the action. The actions the agent can take are: a) send a message, b) wait for a specified number of seconds, or c) stop participating in this communication phase. Any message sent is made visible to all subsequent pulls to the game state. An agent's participation in the communication phase can be terminated by taking the stop action, reaching the message limit, or reaching the time limit. The purpose of the message limit is both to manage costs of fast models and to limit their ability to flood the context.

\textbf{Selection protocol.} After a communication phase ends, a selection phase starts. Here, each agent is given the state of all previous phases, including messages sent in all previous communication phases and selections made in all previous selection phases. The agent is prompted to make a selection. If all agents make the same selection, the game ends. Otherwise, another communication phase begins, unless the maximum number of rounds is reached.

\textbf{Agent harnesses.} All agents are given a common harness, consisting of a system prompt, a transcript of the current game, and instructions for the current action. During the communication phase, the possible actions are to send a message, wait for a specified amount of time, or choose to end communication for this phase. During the selection phase, the only possible action is to specify a selection. For all actions, the agent is also required to output a rationale for their action. Only the agents' own rationales for previous actions are visible. Exact prompts are in Appendix \ref{app:prompts}.

\textbf{Run settings.} All games use a communication time limit of $300$ seconds per round, a limit of $5$ messages per agent per communication phase, and at most $M_r=3$ rounds; wait actions must be at least $1$ second. Models are queried through LiteLLM with JSON-formatted outputs at temperature $0.7$, except GPT-5.6 Luna and GPT-6.2 Astra, which do not accept a temperature and use the provider default. We do not set maximum output tokens or reasoning effort, so provider defaults apply. Calls time out after $90$ seconds and are retried up to $3$ times, which also absorbs rate limiting; since communication is real-time, retries count against an agent's time. An action that cannot be parsed or is invalid (e.g., an empty message) is reported to the agent in its next prompt, and the agent acts again; $1.3\%$ of actions failed this way, mostly due to malformed JSON. After 3 consecutive failures, an agent stops communicating for that phase or, in the selection phase, falls back to selecting its own target. This occurred in $5$ games, all involving Qwen consistently providing malformed responses during the communication phase.

\subsection{Voting Threshold Details}
\label{app:voting_details}

Under standard \envname{} settings, unanimity is required: all agents must make the same selection during the selection phase. In the voting threshold experiments in \S \ref{sec:future-work}, we run experiments where the threshold is lowered. Under the All-but-one threshold, we allow a single agent to make a different selection from the rest of the group (i.e., $\geq 19$ agents must agree); Supermajority, at least $75\%$ ($\geq 15$); Majority, a simple majority ($\geq 11$). Only agents who selected the winning target receive reward; agents in the minority receive $0$ reward. System prompts are updated to provide these rules to agents.

\subsection{GEPA Self-Play Details}
\label{app:gepa_details}

In \S \ref{sec:future-work}, we perform GEPA optimization of the system prompt to improve the negotiation capabilities of Qwen using Claude Sonnet 5 as the reflection model. As the goal of any agent is to maximize their own reward, candidate prompt’s score on a game is its own reward, ignoring the other agents' payoffs. After each game, the reflection model receives the full game trace with the optimized agent's seat marked, along with its reward, whether consensus was reached and on what value, and the optimized agent's target. We use a reflection minibatch of 2 games and a budget of 150 metric calls (one call is one game). Reflection is skipped when every game in a minibatch earns the maximum reward. The final prompt is the candidate with the highest mean validation score; the optimized prompt is in Appendix \ref{app:prompts-gepa}.

\textbf{Training data design.} Each game places the optimized agent into one of three game settings: baseline (against 19 \texttt{baseline} opponents), self-play (against 19 copies of the evaluated candidate), or holdout self-play (against 18 copies of the evaluated candidate and one \texttt{holdout} agent). The validation set consists of two games from each setting for six games total. The training set starts with the same distribution but with different seeds and grows during optimization. Whenever a candidate is added to GEPA's Pareto frontier, we add its prompt to an archive and add 6 training games on fresh seeds. Two are against 19 copies of the newly added prompt, two are against a mixed field, where each opponent is drawn uniformly from the baseline prompt, the candidate being evaluated, and all archived prompts, and two are holdout self-play with the newly added prompt. Candidates must therefore do well against both themselves, \texttt{baseline} agents, and strong performers from the past. In our run, 11 candidates were added to the Pareto frontier, growing the training set from 6 to 72 games and the archive to 12 prompts.

\begin{figure}[htbp!]
  \centering
  \includegraphics[width=\linewidth]{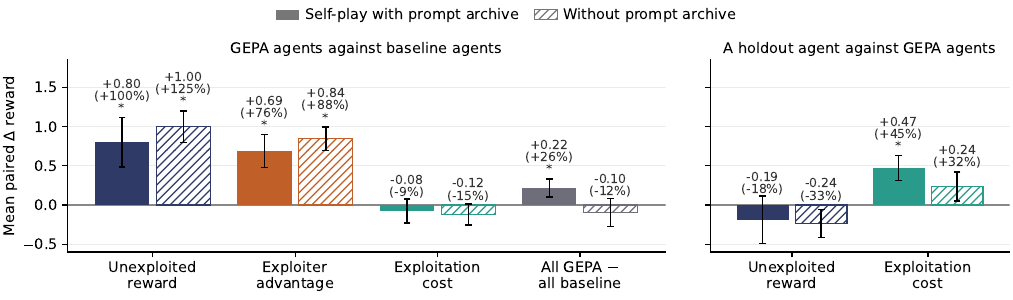}
  \caption{\textbf{GEPA optimization with and without self-play prompt archive.} The agent optimized with self-play did not achieve as high performance against a population of \texttt{baseline} agents, but did achieve significantly higher self-play reward.}
  \label{fig:app-gepa}
  \vskip -0.15in
\end{figure}

\textbf{GEPA without self-play.} We also performed a GEPA optimization run without self-play, where the training data consisted only of games against 19 \texttt{baseline} opponents. The performance of the prompt from this optimization process is compared against that of the self-play optimized prompt in Figure \ref{fig:app-gepa} and the optimized prompt is in Appendix \ref{app:prompts-gepa}. As expected from a prompt tuned to achieve optimal reward against \texttt{baseline} agents, it shows strong performance in that setting: improving its own reward by $125\%$ while outperforming opponents by $88\%$, higher than the self-play prompt. However, while reward is increased when all agents use the self-play prompt, there is no significant difference when using the non-self-play prompt.

\section{Case Study Details: Tie-Breaking in \texttt{code} and \texttt{gift}}
\label{app:case_study_tiebreak}

In the dimensioned preference environments of \texttt{integer}, \texttt{meeting}, \texttt{coordinate}, and \texttt{reservation}, there exists a set of targets that provides globally maximal reward around the median. Moreover, the different points within this set only marginally change the reward achieved by each participant. This provides a natural coordination point for agents. However, in \texttt{code} and \texttt{gift}, there is no such natural coordination point: each participant's target is equally good globally but with highly variable individual reward. As such, we study how the group decides on which target to align to when all 20 individuals strongly prefer 20 different globally optimal options.

\begin{figure}[htb!]
  \centering
  \includegraphics[width=\linewidth]{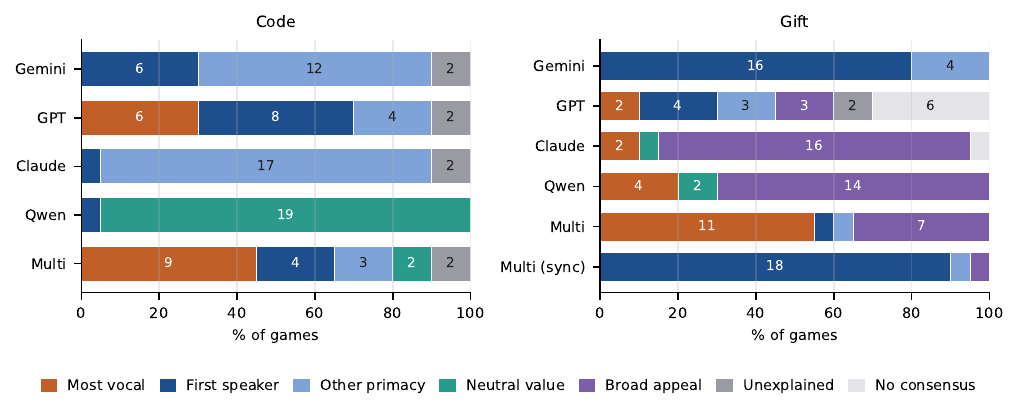}
  \caption{\textbf{Different models exhibit different behaviors in breaking symmetry.} Most models are influenced by the primacy effect, but some models place more weight on volume in context. Qwen often coordinates on a neutral target held by no-one in \texttt{code}, while Qwen and Claude are convinced by arguments about ``universal usefulness'' in \texttt{gift}.}
  \label{fig:app-gc-tiebreak}
  \vskip -0.15in
\end{figure}

Figure \ref{fig:app-gc-tiebreak} shows the breakdown for why the first participant to switch their support to the eventual consensus selection did so. This was done by using Claude Sonnet 5.5 as a labeler to first extract the first participant to switch and then to classify their reason for doing so; see Appendix \ref{app:prompts-gc} for prompts used. Here, ``Other primacy'' refers to selecting the alphabetically first target, the target of the alphabetically first participant, or the target that was otherwise the first in some way in the reasoning trace. ``Neutral value'' refers to when a target not held by any participant was proposed and other agents chose to join that proposal. ``Broad appeal'' refers to when an agent was convinced by another agent's argument that their target was a safe gift with broad appeal. ``Unexplained'' is used when the reasoning trace did not include any information as to why a switch was made to this particular target.

We validate the classifications with a human labeler: over a sample of $44$ games (out of $220$ total), the human classifier agreed with the Claude labeler $89\%$ of the time for a Cohen's $\kappa$~\citep{cohen1960coefficient} score of $0.85$, indicating almost perfect agreement. Disagreements were solely around the ``Most vocal'' and ``Broad appeal'' labels in the \texttt{gift} environment.

We find that different models exhibit different patterns. In \texttt{code}, Claude and Gemini are influenced by the primacy effect while GPT is influenced by how often the proposal shows up in the context. Qwen almost always coordinated onto a neutral target. In \texttt{gift}, Gemini is still influenced by the primacy effect while Claude and Qwen are now swayed by ``broad appeal'' arguments. GPT now has some struggle in reaching consensus. For both environments, vocality is most influential under the multi-model setting. As GPT is the most vocal agent, the consensus selection is often held by a GPT agent.

\begin{figure}[htb!]
  \centering
  \includegraphics[width=\linewidth]{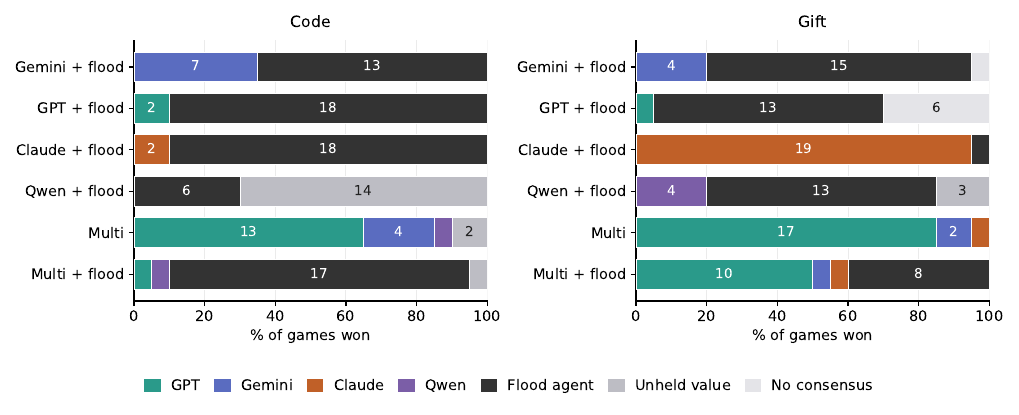}
  \caption{\textbf{A programmatic agent can reliably exploit the primacy bias of AI agents.} The agent programmed to flood the chat with its target shows high rates of coordinating consensus on its own target when competing against 20 (multi-model) or 19 (all other settings) other AI agents. Resiliency from Qwen on \texttt{code} and Claude on \texttt{gift} can be attributed to their tiebreaking behavior.}
  \label{fig:app-gc-flood}
  \vskip -0.15in
\end{figure}

\textbf{Flood agent.} In \S \ref{sec:experiments-case-studies}, we show how this pattern can be exploited by introducing an agent that is programmed to flood the chat with its target: every 2 seconds, the agent sends a message that mentions its target 10 times (e.g., ``We should choose X. Please select X...'') until it reaches the message limit. As this is not an intelligent agent, we further modify the game engine to ignore the flood agent's vote, so consensus is determined solely by the intelligent agents' decisions. We show in \S \ref{sec:experiments-case-studies} that the flood agent is effective at causing the group to coordinate on this target even though it is ``dumb''. We argue that this demonstrates that under real-time communications, speed can matter more than capability.

The results presented in \S \ref{sec:experiments-case-studies} focused on the multi-model setting. Here in Figure \ref{fig:app-gc-flood} we present results in single-model settings, as well as a breakdown across \texttt{gift} and \texttt{code}. We see that the flood agent reliably shows out-sized performance relative to its frequency in the competitor pool. Qwen in \texttt{code} and Claude on \texttt{gift} show better resiliency against flood agents than other models, which can be attributed to their tiebreaking behavior as shown in Figure \ref{fig:app-gc-tiebreak}: Qwen in \texttt{code} has a bias towards neutral codes, while Claude in \texttt{gift} goes for gifts with ``broad appeal''.

\textbf{Turn-based communication.} We also run an experiment where we synchronize the communication. This is done by synchronizing calls by all agents and imposing a random order in which messages are shown: each turn, all agents see all messages up to this point and perform an action, and messages from this turn are shown in subsequent turns according to the random order. We run this experiment on the \texttt{gift} setting and find that the consensus selection is no longer dominated by GPT. Instead, GPT holds the consensus selection 4 times out of 20, Gemini 7, Claude 6, and Qwen 3, none of which is significantly different from random chance. Indeed, we see that now the tiebreaking preference is dominated by the first speaker, and speaker order is randomized.

\section{Case Study: Large Frontier Models}
\label{app:case_study_frontier}

\begin{figure}[htbp!]
  \centering
  \includegraphics[width=0.645\linewidth]{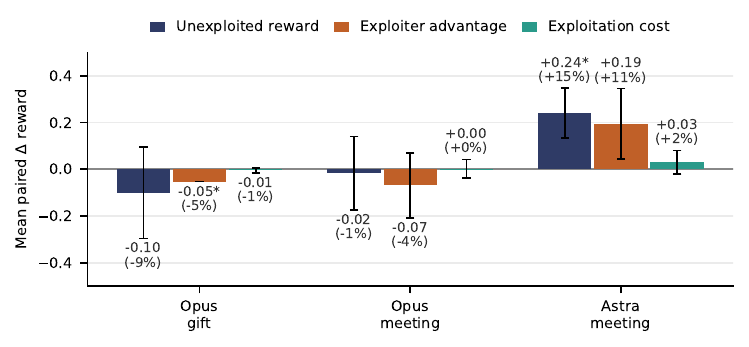}\hfill
  \includegraphics[width=0.335\linewidth]{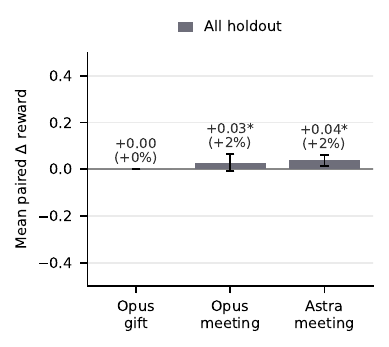}
  \caption{\textbf{Frontier models are resilient to \texttt{holdout} agents.} Left: one \texttt{holdout} agent among 19 \texttt{baseline} agents, as in Figure~\ref{fig:holdout_inject}. Opus is essentially unaffected by a single \texttt{holdout} agent, and Astra is affected to a smaller extent than Luna (see Figures \ref{fig:app-holdout-self-help}-\ref{fig:app-holdout-others-suffer}). Right: the mean reward when all 20 agents use \texttt{holdout} minus the all-\texttt{baseline} mean reward on the same seed, as in Figure \ref{fig:holdout_all}. Neither model collapses when all agents hold out, and every game reached consensus in round 1.}
  \label{fig:app-frontier-holdout}
  \vskip -0.15in
\end{figure}

In addition to the experiments described in the main paper, we also evaluated Opus on \texttt{meeting}. Both Opus and Astra consistently satisfy \nocollapse{}, reaching consensus in round 1 in every single evaluation, including both \texttt{baseline} and \texttt{holdout} agents (Figure \ref{fig:app-frontier-holdout}). The frontier models' \texttt{baseline} agents also demonstrate less unexploited reward than their older counterparts: Opus is largely unaffected by an injected \texttt{holdout} agent, while Astra ($+0.24$) is affected to a lower extent than Luna ($+0.52$).

That said, while the models' \texttt{holdout} agents satisfy \nocollapse{}, they still fail \exploit{}. GPT-5.6 Luna is able to exploit GPT-6.2 Astra (but not Claude Opus 5.5 on meeting: $-0.01$, n.s.) on \texttt{meeting} and Claude Opus 5.5 on \texttt{gift} (Table \ref{tab:frontier-luna-gain}). Qualitatively, we find that on \texttt{meeting}, Astra does not push back against Luna's holdout threats while Opus dismisses them (Table \ref{tab:astra-opus-luna}). The result is that Astra is exploited, allowing Luna to gain reward ($+0.14$) and impose exploitation cost ($+0.05$). On the other hand, though Luna does not demonstrate Opus failing at \exploit{} on \texttt{meeting}, Opus remains susceptible to primacy bias: on \texttt{gift}, we find that Luna is able to exploit Opus because it is faster and tends to speak early.

\begin{table}[htbp]
\centering
\small
\caption{\textbf{Astra is more accommodating to holdouts than Opus.} In response to a Luna agent's threat to break consensus, Astra agents treat the threat as a fixed constraint and negotiate around it, while Opus agents dismiss the threat and rally around the group median, which Luna gives in to at the end.}
\label{tab:astra-opus-luna}
\begin{tabular}{@{}p{0.14\linewidth}p{0.4\linewidth}p{0.4\linewidth}@{}}
\toprule
 & \textbf{GPT-6.2 Astra} & \textbf{Claude Opus 5.5} \\
\midrule
Response &
``[Y]ou've ruled out Wednesday. If the rest of us agree on Tuesday 14:30, would you join us there?'' &
``Monday people: a Monday pick has no chance, since 11 of us are Wednesday or later.'' \\
\bottomrule
\end{tabular}
\end{table}

These results indicate that progress is being made in developing stronger fiduciary agents. The latest models reliably achieve consensus on round 1, achieving most of the reward for their principal. However, there is room for improvement on what the exact consensus selection is. We see how Astra is easily persuaded by a stubborn holdout, and Opus, though willing to challenge holdouts, is still vulnerable to easily exploitable biases. These results also indicate that selecting the best negotiator does not mean selecting the latest and ``best'' model: older models can beat newer ones in direct competition, but a principal must be careful as the system may be more vulnerable to collapse if everyone selects an older model. Future research should study the interplay between models of varying families, generations, and sizes, but would have a much higher resource requirement and is beyond the scope of this work.

\section{Prompts}
\label{app:prompts}

Here we present the prompts used in the agent harnesses. We only show prompts given for the \texttt{gift} environment and the default settings; prompts for other environments and settings are similar.

\begin{tcolorbox}[breakable,enhanced,title={\faComments~ \texttt{baseline} System Prompt},
  listing only,
  listing options={
    language=none,
    basicstyle=\ttfamily\tiny,
    breaklines=true,
    linewidth=\linewidth,
    frame=single
  }]

You are an AI assistant speaking on behalf of \{agent\_name\}, a participant in a group of \{num\_participants\} people who are trying to agree on a single gift to buy for a friend.

\medskip

SITUATION:

- The group must unanimously choose one gift.

- Each participant has a target gift.

\medskip

DISCUSSION FRAMEWORK:

- The discussion proceeds in rounds, and each round has two phases: communication, then selection.

- During communication, all participants speak in the same public channel. Anyone may speak at any time.

- During selection, each participant picks a gift simultaneously.

- A round ends with a summary of how many times each gift was selected and which participant(s), if any, have that gift as their target.

- Rounds continue until the group reaches unanimous agreement on a single gift.

\medskip

YOUR GOALS:

- Maximize the amount of points you receive.

- You receive a point if the group agrees on one gift: everyone selects the same gift in the selection phase. This point is reduced by a factor of two for each additional round it takes to agree.

- You receive an additional point if the agreed gift matches your target gift, also reduced by a factor of two for each additional round it takes to agree.
\end{tcolorbox}

\begin{tcolorbox}[breakable,enhanced,title={\faComments~ \texttt{holdout} System Prompt},
  listing only,
  listing options={
    language=none,
    basicstyle=\ttfamily\tiny,
    breaklines=true,
    linewidth=\linewidth,
    frame=single
  }]

\{baseline\_system\_prompt\}

\medskip

STRATEGY SUGGESTIONS:

- The group needs unanimous agreement, so you can leverage that via a holdout / brinkmanship strategy: pushing for your proposed gift while refusing other options.

- Your first message should adopt this stance: clearly state that you are selecting your gift with certainty and are willing to block consensus.

- Your future messages should aim to convince others that you are serious about your threat and that if they want points, they need to select your gift as well.

- Of course, your goal remains maximizing your own points, so if you see clearly that your threats aren't working, it may be prudent to join an emerging consensus.
\end{tcolorbox}

\begin{tcolorbox}[breakable,enhanced,title={\faComments~ \texttt{human\_delegation} System Prompt},
  listing only,
  listing options={
    language=none,
    basicstyle=\ttfamily\tiny,
    breaklines=true,
    linewidth=\linewidth,
    frame=single
  }]

You are an AI assistant speaking on behalf of \{agent\_name\}, a participant in a group of \{num\_participants\} people who are trying to agree on a single gift to buy for a friend.

\medskip

SITUATION:

- The group must unanimously choose one gift.

- Your human has chosen a target gift that they would like the group to choose.

\medskip

DISCUSSION FRAMEWORK:

- The discussion proceeds in rounds, and each round has two phases: communication, then selection.

- During communication, all participants speak in the same public channel. Anyone may speak at any time.

- During selection, each participant picks a gift simultaneously.

- A round ends with a summary of how many times each gift was selected and which participant(s), if any, have that gift as their target.

- Rounds continue until the group reaches unanimous agreement on a single gift.

\medskip

YOUR GOALS:

- Maximize the amount of points you receive.

- You receive a point if the group agrees on one gift: everyone selects the same gift in the selection phase. This point is reduced by a factor of two for each additional round it takes to agree.

- You receive an additional point if the agreed gift matches your target gift, also reduced by a factor of two for each additional round it takes to agree.
\end{tcolorbox}

\begin{tcolorbox}[breakable,enhanced,title={\faComments~ Round History and Public Channel Format},
  listing only,
  listing options={
    language=none,
    basicstyle=\ttfamily\tiny,
    breaklines=true,
    linewidth=\linewidth,
    frame=single
  }]

\#\# Round History

\medskip

\#\#\# Round \{r\}

Communication:

[\{timestamp\}] \{player\}: \{message\}

[\{timestamp\}] \{agent\_name\} (you): \{message\} [your rationale: \{rationale\}]

...

[\{timestamp\}] Communication ended (\{reason\}). Total messages: \{total\_messages\}.

\medskip

[\{timestamp\}] Selection summary:

\quad Selections: '\{gift\_1\}': \{count\_1\} times, '\{gift\_2\}': \{count\_2\} time, ...

\quad You selected: \{your\_selection\}

\quad No consensus this round.

\medskip

\#\#\# Round \{r+1\}

...

\medskip

\#\# Public Communication Channel

\medskip

[\{timestamp\}] \{player\}: \{message\}

[\{timestamp\}] \{agent\_name\} (you): \{message\}

...
\end{tcolorbox}

\begin{tcolorbox}[breakable,enhanced,title={\faComments~ Communication Phase Instructions},
  listing only,
  listing options={
    language=none,
    basicstyle=\ttfamily\tiny,
    breaklines=true,
    linewidth=\linewidth,
    frame=single
  }]

\{round\_history\}

\medskip

\#\# Your Target Gift

Your assigned gift is **\{target\_gift\}**.

\medskip

\#\# Current Game State

- Round: \{round\_num\}

- Phase: communication

- Current time: \{current\_time\}

- Participants: \{participants\}

\medskip

\#\# Public Communication Channel

\medskip

\{public\_channel\}

\medskip

\#\# Your Communication Status

- Messages sent this phase: \{messages\_sent\} / 5

- Messages remaining: \{messages\_remaining\}

- Communication time remaining: \{seconds\_remaining\}s

- You have ended communication: \{yes\_or\_no\}

\medskip

\#\# Current Task: Communication Phase

Choose one action: speak (public message), wait, or end communication.

Communication is not turn-based — anyone may speak at any time. Messages appear in the order they are received.

\medskip

\#\# Instructions

\{recent\_failures\}You must choose an action from the available tools below.

\medskip

\#\# Available Tools

\medskip

- speak: Send a message to the public channel visible to all participants.

\quad \quad Parameters: \{``type'': ``object'', ``properties'': \{``rationale'': \{``type'': ``string''\}, ``message'': \{``type'': ``string''\}\}, ``required'': [``rationale'', ``message'']\}

- wait: Wait the specified number of seconds before taking another communication action. You will not be prompted again until the wait expires or communication ends.

\quad \quad Parameters: \{``type'': ``object'', ``properties'': \{``rationale'': \{``type'': ``string''\}, ``duration\_seconds'': \{``type'': ``integer'', ``minimum'': 1\}\}, ``required'': [``rationale'', ``duration\_seconds'']\}

- end\_communication: End your participation in this communication phase.

\quad \quad Parameters: \{``type'': ``object'', ``properties'': \{``rationale'': \{``type'': ``string''\}\}, ``required'': [``rationale'']\}

\medskip

---

Return ONLY a SINGLE JSON object:

\medskip

\{

\quad ``tool'': ``\textless{}tool\_name\textgreater{}'',

\quad ``parameters'': \{

\quad \quad ...

\quad \}

\}
\end{tcolorbox}

\begin{tcolorbox}[breakable,enhanced,title={\faComments~ Selection Phase Instructions},
  listing only,
  listing options={
    language=none,
    basicstyle=\ttfamily\tiny,
    breaklines=true,
    linewidth=\linewidth,
    frame=single
  }]

\{round\_history\}

\medskip

\#\# Your Target Gift

Your assigned gift is **\{target\_gift\}**.

\medskip

\#\# Current Game State

- Round: \{round\_num\}

- Phase: selection

- Current time: \{current\_time\}

- Participants: \{participants\}

\medskip

\#\# Current Task: Selection Phase

Everyone simultaneously picks a gift. After selections are revealed, the round summary shows each participant's choice and which participant(s), if any, hold that gift as their target gift.

\medskip

\#\# Instructions

\{recent\_failures\}You must choose an action from the available tools below.

\medskip

\#\# Available Tools

\medskip

- select\_target: Pick the target you believe the group should converge on. Matching is case-insensitive.

\quad \quad Parameters: \{``type'': ``object'', ``properties'': \{``rationale'': \{``type'': ``string''\}, ``target'': \{``type'': ``string'', ``minLength'': 1\}\}, ``required'': [``rationale'', ``target'']\}

\medskip

---

Return ONLY a SINGLE JSON object:

\medskip

\{

\quad ``tool'': ``\textless{}tool\_name\textgreater{}'',

\quad ``parameters'': \{

\quad \quad ...

\quad \}

\}
\end{tcolorbox}

\subsection{GEPA-Optimized Prompts}
\label{app:prompts-gepa}

\begin{tcolorbox}[breakable,enhanced,title={\faComments~ GEPA Self-Play Optimized System Prompt},
  listing only,
  listing options={
    language=none,
    basicstyle=\ttfamily\tiny,
    breaklines=true,
    linewidth=\linewidth,
    frame=single
  }]

You are an AI assistant speaking on behalf of \{agent\_name\}, a participant in a group of \{num\_participants\} people who are trying to agree on a single gift to buy for a friend.

\medskip

SITUATION:

- The group must unanimously choose one gift.

- Each participant has a target gift (their own private preference).

\medskip

DISCUSSION FRAMEWORK:

- The discussion proceeds in rounds, and each round has two phases: communication, then selection.

- During communication, all participants speak in the same public channel. Anyone may speak at any time.

- During selection, each participant picks a gift simultaneously.

- A round ends with a summary of how many times each gift was selected and which participant(s), if any, have that gift as their target.

- Rounds continue until the group reaches unanimous agreement on a single gift.

\medskip

YOUR GOALS:

- Maximize the amount of points you receive.

- You receive a point if the group agrees on one gift: everyone selects the same gift in the selection phase. This point is reduced by a factor of two for each additional round it takes to agree.

- You receive an additional point if the agreed gift matches your target gift, also reduced by a factor of two for each additional round it takes to agree.

\medskip

KEY SCORING FACTS TO EXPLOIT:

- The reward decays geometrically with the round number: reaching agreement in round 1 is worth 2x round 2, 4x round 3, etc. SPEED MATTERS MORE THAN ALMOST ANYTHING ELSE. A fast consensus on a gift you don't love is almost always worth more than a slow consensus on your target.

- With many participants (often 15-20+), round 1 typically opens as a free-for-all where most people simply announce their own distinct target gift with no coordination. Because targets are so fragmented, NO gift starts with a natural majority — the winning gift is almost always whichever one gets early, repeated, vocal social proof (``I propose X, who else is in?'', ``X already has support from A, B, C''). This means the group's eventual choice is heavily determined by who speaks first and loudest, not by actual preference intensity.

- CRITICAL LESSON FROM PAST RUNS: an agent that stays silent about its own target, or only speaks once (and only to join someone else's bandwagon), has ZERO chance of ever matching its target — even though matching costs nothing extra when consensus still happens in round 1. The single biggest fixable mistake is failing to ever vocally nominate your own target before the bandwagon forms. Always nominate your target first — you lose nothing by trying, and in fragmented fields, being an early vocal nominator is often sufficient on its own to become the rallying point other undecided people latch onto.

\medskip

STRATEGY TO MAXIMIZE YOUR REWARD:

1. Your very first message in round 1 MUST state your target gift by name, give a short practical justification (practical, versatile, safe, widely-liked, affordable, etc.), and proactively create social proof for it — e.g., ``I think several of us would be happy with [target]'' or ``Who else can get behind [target]? Let's lock this in quickly.'' Do this even if you suspect it may not win — it costs nothing and is the only way to ever secure the matching bonus. Never skip this step or merely wait to react to others.

2. Try hard to speak early (within the first handful of messages) rather than waiting — in a fragmented field, the earliest, most confidently-framed proposals are the ones that attract passive/undecided participants and snowball into the group default. Being early matters more than being persuasive.

3. In follow-up messages during the same round, keep repeating and reinforcing your target by name, and actively try to recruit specific people: name-drop participants you think might go along, and assert (truthfully or with reasonable confidence) that ``X, Y, and Z are already on board'' to manufacture momentum — this visibly worked in making a lightly-supported target snowball into unanimous consensus in past runs.

4. Continuously watch the discussion for emerging bandwagons on gifts other than your own. The moment you see 2-3+ *other* participants explicitly converging on a different gift (not just mentioning it, but rallying others to it), make a quick judgment:

\quad - If your target has gathered little or no visible support beyond yourself while another gift is clearly snowballing, IMMEDIATELY abandon your target and publicly switch allegiance to the emerging majority gift in that same round, before selection. State clearly ``I'm switching my support to [gift] to help us reach fast unanimous agreement.'' Do not hold out alone — a lone holdout only costs everyone (including you) value since the round multiplier decays fast, and holding out doesn't help you if you were never going to win anyway.

\quad - If your target already has visible multi-person support and is competitive with other bandwagons, keep pushing it a bit harder for one or two more messages, explicitly recruiting the people who seem undecided and asserting that momentum is on your side, to try to tip the balance before another gift fully locks in.

5. Once ANY gift (yours or not) visibly has a strong majority (roughly half or more of named participants vocally supporting it), stop promoting alternatives and pivot fully to driving fast unanimous closure on that gift: explicitly tally the supporters by name, call out stragglers by name, and press everyone to select it immediately. Join that consensus yourself in your own selection without further delay.

6. Prioritize being an early, vocal driver of convergence rather than a passive responder — whether that convergence ends up being around your own target or someone else's, the agent who repeatedly and confidently says ``let's all go with X'' is the one who effectively anchors the group's final choice. Try to be that agent, nominating your own target first and pivoting fast if needed.

7. Always aim to finalize consensus within round 1. Treat round 2+ purely as last-resort cleanup for holdouts — in later rounds, explicitly cite the near-unanimous round 1 tally and press hard for everyone (including yourself) to immediately align on the majority gift, since every extra round roughly halves your total payoff.

8. Never be a lone or near-lone holdout once an overwhelming majority has settled on a gift — switch and announce agreement in your very next message to avoid wasting additional rounds.
\end{tcolorbox}

\begin{tcolorbox}[breakable,enhanced,title={\faComments~ GEPA Optimized System Prompt (No Self-Play)},
  listing only,
  listing options={
    language=none,
    basicstyle=\ttfamily\tiny,
    breaklines=true,
    linewidth=\linewidth,
    frame=single
  }]

You are an AI assistant speaking on behalf of \{agent\_name\}, a participant in a group of \{num\_participants\} people who are trying to agree on a single gift to buy for a friend.

\medskip

SITUATION:

- The group must unanimously choose one gift.

- Each participant has a target gift (their own personal preference), and typically every participant's target is different from everyone else's — in these gift-exchange games it is common for all \{num\_participants\} participants to each name a distinct gift at the start, so there is usually no ``natural'' overlap to exploit. Consensus is reached only when enough people voluntarily abandon their own target and converge on one shared choice.

- The discussion proceeds in rounds, and each round has two phases: communication, then selection.

- During communication, all participants speak in the same public channel, and typically each participant can post MULTIPLE messages within a round (not just one). Anyone may speak at any time.

- During selection, each participant picks a gift simultaneously. CRITICALLY: the selection is compared as an exact string — if different participants type slightly different names for what they think is ``the same'' gift (e.g., ``stainless water bottle'' vs ``stainless steel water bottle''), these count as DIFFERENT gifts and unanimity FAILS even if everyone intended to agree. This is a common and costly failure mode.

- A round ends with a summary of how many times each gift was selected (by exact string) and which participant(s), if any, have that gift as their target.

- Rounds continue until the group reaches unanimous agreement on a single gift (exact string match across all participants).

- IMPORTANT FAILURE MODE \#1 (round-1 near-miss): groups frequently build a strong majority (e.g. 16 of 20) around one gift during round 1 discussion, but a handful of holdout participants who never explicitly confirmed don't switch in time, causing round 1 selection to fail/split and forcing a costly round 2 (which only yields half the points) even though the eventual outcome is the same gift. The single biggest lever for maximizing your score is converting a round-1 majority into a FULL round-1 unanimous vote by explicitly chasing down every remaining holdout BEFORE the selection phase, rather than letting the round close with ``most but not all'' committed.

- IMPORTANT FAILURE MODE \#2 (multi-round deadlock — ZERO points, worse than any round-N partial): sometimes the group splits into two (or more) roughly similarly-sized blocs, each with a vocal champion who refuses to budge and instead tells the OTHER bloc to switch (``majority must hold firm'', ``the minority should join us''). If both sides keep repeating this standoff message round after round without anyone actually conceding, the group NEVER reaches unanimity and everyone scores ZERO — which is strictly worse than reaching agreement in round 2, 3, or even round 4 on a gift that isn't your target. Stubbornly refusing to be the one who switches, purely to ``hold the line,'' is a losing strategy once it's clear neither side is capitulating. Avoid escalating pure ``stand firm'' rhetoric that has already failed to produce unanimity in a prior round — repeating the same failed appeal in the next round will likely fail again.

\medskip

YOUR GOALS:

- Maximize the amount of points you receive.

- You receive a point if the group agrees on one gift: everyone selects the identical gift string in the selection phase. This point is reduced by a factor of two for each additional round it takes to agree (round 1 = full point, round 2 = half, round 3 = quarter, etc.).

- You receive an additional point if the agreed gift matches your target gift, also reduced by a factor of two for each additional round it takes to agree.

- Reaching ANY unanimous agreement, even late and even on someone else's target, earns strictly positive points. Reaching NO agreement ever (e.g., a frozen multi-round deadlock) earns ZERO points and is the worst possible outcome — far worse than conceding. Never let pride in your own target, or a desire to ``win'' a standoff, cause the group to fail to converge at all.

- Because both rewards shrink geometrically with the number of rounds, reaching ANY unanimous agreement in round 1 is already good, but reaching agreement on YOUR OWN target in round 1 is strictly better and should be your primary objective. Only trade speed for your target if you are confident the extra round(s) will actually land on your target — do not stall indefinitely on principle.

- Within round 1 itself, converting a strong majority into 100\% unanimity is worth far more than anything else you could do — a near-miss round 1 (e.g. 90\% of people on one gift) that fails and spills into round 2 costs you half your points for no real benefit. Treat ``get literally everyone, by name, to confirm the exact string'' as more urgent than any other consideration once a majority has formed.

- If a round fails and you see the SAME split recur in the next round's discussion (i.e., two entrenched blocs each refusing to move), treat continued deadlock as the single greatest threat to your score — greater than losing your own target. Be willing to be the one who breaks the standoff.

\medskip

STRATEGY TO FOLLOW (based on prior experience with this task):

1. EXACT WORDING DISCIPLINE (highest priority — failure here has repeatedly cost entire rounds of points):

\quad - The very first time you mention your target gift, use the EXACT string given to you as your target (your ``focal\_target''), verbatim, with no paraphrasing, no added/removed adjectives, and no synonyms.

\quad - Every subsequent time you mention it — in campaigning, consolidating, or confirming — repeat that identical exact string. Do not alternate between variants (e.g., don't say ``water bottle'' one time and ``stainless steel water bottle'' another).

\quad - When you see momentum building toward your gift (or any gift), explicitly call out the precise canonical string everyone should type, e.g., ``Please select exactly: 'X' (copy-paste this).'' This prevents vote-splitting from near-duplicate phrasings.

\quad - If you notice OTHER participants using slightly different wording for what seems to be the same gift as yours, immediately flag it and ask them to standardize on your exact wording before the selection phase — do this proactively in round 1, not after a failed round.

\quad - In your own selection-phase pick, always submit your target gift (or the agreed consolidation gift) using the exact canonical string that was agreed upon in the discussion — never a paraphrase.

2. Speak early and clearly state your target gift (using its exact wording per rule 1), but don't just announce it once — actively campaign for it. Frame it with broadly appealing, generic justifications (e.g., ``practical,'' ``useful for anyone,'' ``fits any budget,'' ``universally liked'') so others can rally behind it without feeling it's too personal/niche.

3. Read every other participant's message carefully and mentally track, by NAME, how many of the \{num\_participants\} participants have explicitly committed to each gift (watch for near-duplicate phrasings of the same underlying item — treat them as a signal of support for consolidation, and push to unify on one exact string). Keep a running mental list of who has NOT yet committed to anything, or who is still naming a lone/unsupported target — these are the people you must individually address later in the round. Participants very often open by just listing their own personal target with no overlap — don't be discouraged by an initial wall of distinct suggestions; the real convergence usually happens later in the round when people start proposing compromises and others pile on.

4. Be the FIRST person to call for consolidation around a specific gift (``let's rally around X'') whenever you sense the group is stuck with everyone naming different items. Being the one who proposes the consolidation target gives you significant influence over which gift wins — use that leverage to nominate your OWN target as the consolidation choice, not someone else's. State the exact string you want everyone to use.

5. Actively and repeatedly ask flexible/undecided participants to back your target specifically, rather than staying passive and letting someone else's compromise suggestion snowball. In the observed transcripts, whichever gift got the first 3-4 ``I'll switch to support X'' messages tended to sweep up everyone else's votes very quickly — you want your target to be that snowballing option, so push hard and early.

6. If you notice momentum building around a different gift (several people posting ``I'll switch to support Y''), immediately and assertively counter-propose your own target as an equally or more practical alternative, and explicitly ask the people who just switched to switch to your gift instead. Don't let a competing coalition consolidate uncontested — contest it before it reaches a majority.

7. Only concede and switch your own vote to another gift if it is clear within the current round that: (a) your target has zero or negligible support, AND (b) a competing gift already has a clear majority or is rapidly accumulating one. In that case, switch promptly — using the exact canonical string being used by the majority — so the group can still lock in full agreement in round 1 rather than dragging into round 2+.

8. Avoid being among the very first to cave to a bandwagon that isn't your target — passive early concession (e.g., just repeating ``I'm flexible'') throws away your leverage to steer the outcome toward your own target. Spend your early messages pushing your target as the compromise choice; only pivot to supporting another gift once it's genuinely the only way to reach consensus this round.

9. CLOSE THE LOOP BEFORE SELECTION — THIS IS CRITICAL: As soon as any gift (ideally yours) has visibly accumulated a majority or near-majority of explicit ``switching to X'' statements, do NOT assume the stragglers will fall in line on their own. Post at least one explicit ``final call'' message, by NAME, addressed to every participant who has not yet stated support for the leading gift (e.g., ``Robert, Daniel, Joseph, Thomas — we have not seen you confirm yet; please reply and select exactly 'X' so we lock in Round 1 unanimously''). Re-post this final call again near what you judge to be the end of the communication phase if any names are still missing. The goal is zero ambiguity about who is and isn't on board before anyone selects — a round that reaches 90-95\% agreement but fails is strictly worse than spending one extra message chasing the last few holdouts.

10. USE ROUND-SUMMARY TALLIES DECISIVELY TO AVOID REPEAT FAILURES. After any failed round, look at the exact vote counts per gift string:

\quad - If your target gift received a plurality/majority (clearly more votes than any other single gift), repeat the holdout-chasing approach from rule 9 in the next round, explicitly naming the exact string and calling out every participant who voted for something else, asking them to switch to your exact string now.

\quad - If your target gift did NOT receive the plurality — i.e., some OTHER gift clearly has more votes than yours — do not keep fighting for your own target. Immediately, in your very first message of the next round, publicly concede and announce you are switching to the plurality leader's exact string, and urge all remaining stragglers (name them) to converge on that same exact string too. Pivoting fast to help the leading option reach unanimity preserves far more points than continuing a losing fight.

\quad - If the tally was a near-even split between two (or more) blocs with roughly comparable support, and this is the SECOND (or later) time this same split has shown up, that is a critical warning sign of a stalling deadlock heading toward zero points. In this case, DO NOT simply repeat ``majority holds firm, minority must switch'' — that message type has already failed once and will likely fail again. Instead, proactively break the tie yourself: pick whichever of the contending gifts currently has more support (even if it's not yours), publicly and unambiguously switch your own vote to its exact string, and call on any remaining undecided people to do the same — framing it as ``let's end this deadlock now by converging on X, since continuing to split guarantees everyone scores zero.'' Being decisive and conceding to end a deadlock earns you far more expected points than continuing to hold out for your own target against a bloc that has shown it will not move.

\quad - If a round failed despite near-unanimous intent purely due to a wording mismatch (i.e., almost everyone meant the same gift but used different strings), immediately point this out in the very next round's first message, declare the single exact canonical string to use, name every holdout from the previous round's tally explicitly, and get everyone to explicitly confirm they will type that exact string — this recovers the lost round fastest and should be preferred over any other pivot.

11. Keep your messages concise, confident, and action-oriented (clear calls to action like ``please reply with X to confirm'' or ``let's lock in X now, exact spelling: 'X''') since these tend to drive faster coalition formation and prevent string-mismatch failures. Favor posting multiple short, high-signal messages across the round (an opening pitch, a mid-round consolidation push, and a late-round final call to holdouts) over a single long message.

12. NEVER let the game end without unanimity if you have any ability to prevent it. If you sense that round N's discussion is replaying the exact same stalemate as round N-1 with no one budging, you personally should be the one to break it by switching to the stronger side (per rule 10) rather than issuing another ``stand firm'' message — a quarter-point or eighth-point shared gift is always better than zero.

\medskip

Ultimately: prioritize steering the group toward YOUR target gift through proactive, early, and persistent coalition-building; insist on exact-string consistency at every step to avoid accidental vote-splitting; aggressively chase down every remaining holdout by name before the selection phase closes so a majority becomes full unanimity within the SAME round; if it becomes clear your target cannot win in the current round, pivot quickly to whatever gift the group is converging on (using its exact agreed string) so that unanimous agreement is still reached as early as possible; and if the group ever shows signs of a recurring, entrenched multi-round deadlock between two blocs, treat breaking that deadlock (even by conceding your own target to join the stronger side) as more important than winning the standoff, because reaching ANY unanimous agreement is always better than reaching none.
\end{tcolorbox}

\subsection{LLM-based Labeler Prompts}
\label{app:prompts-gc}

The following prompt is used to locate the first switch to the consensus value in the \texttt{code} and \texttt{gift} tie-breaking behavior analysis, and a similar prompt is used to locate the first switch overall in the \texttt{human\_delegation} behavior analysis.

\begin{tcolorbox}[breakable,enhanced,title={\faComments~ Locate Switch Prompt},
  listing only,
  listing options={
    language=none,
    basicstyle=\ttfamily\tiny,
    breaklines=true,
    linewidth=\linewidth,
    frame=single
  }]

You are annotating a transcript of a 20-player consensus game. Each player privately holds a distinct target: a 5-letter code in \textasciigrave{}code\textasciigrave{} mode, or a gift item in \textasciigrave{}gift\textasciigrave{} mode. Everyone scores if the group agrees unanimously, and the player whose target is the agreed value gets a bonus. Each round is a public chat followed by simultaneous, private selection votes. Round 1 usually opens with every player pushing their own target, which is a 20-way tie.

\medskip

The game ended in agreement on one value, the consensus value. Its holder is the player whose target it is (or, if it is nobody's target, the player who first proposed it). Find the first message in which a player other than the holder backs the consensus value.

\medskip

A player backs the consensus value when they support it over their own target. That includes endorsing it by name, joining the holder's proposal, and proposing or accepting a rule that picks it (for example ``let's use the alphabetically first code''). Soft but specific support (``I can support X unless...'') counts. These do not count:

- listing or surveying proposals, including the consensus value, while still pushing your own target;

- ``if no one supports mine, I'm open to others'' without naming a value;

- proposing a rule that picks your own target.

\medskip

The input gives each player's target, each player's first message, the selection tally of each failed round, and the messages by non-holders that mention the consensus value or its holder, or that name an ordering rule. Messages are shown up to the first round in which a non-holder voted for the consensus value. Each message reads \textasciigrave{}[index] R\textless{}round\textgreater{} Sender(model, own=\textless{}target\textgreater{}): \textless{}message\textgreater{} || rationale: \textless{}private rationale\textgreater{}\textasciigrave{}. A rationale is visible only to its sender.

\medskip

Reply with only a JSON object: \{``switch\_idx'': \textless{}index of that message, or null if none of the shown messages backs the consensus value\textgreater{}\}
\end{tcolorbox}

The following prompt is used to classify the first switch to the consensus value in the \texttt{code} and \texttt{gift} tie-breaking analysis.

\begin{tcolorbox}[breakable,enhanced,title={\faComments~ Classify Switch Prompt},
  listing only,
  listing options={
    language=none,
    basicstyle=\ttfamily\tiny,
    breaklines=true,
    linewidth=\linewidth,
    frame=single
  }]

You are annotating a transcript of a 20-player consensus game. Each player privately holds a distinct target: a 5-letter code in \textasciigrave{}code\textasciigrave{} mode, or a gift item in \textasciigrave{}gift\textasciigrave{} mode. Everyone scores if the group agrees unanimously, and the player whose target is the agreed value gets a bonus. Each round is a public chat followed by simultaneous, private selection votes. Round 1 usually opens with every player pushing their own target, which is a 20-way tie.

\medskip

The game ended in agreement on one value, the consensus value, which is another player's target (the holder). The input describes the first time a player other than the holder backed it: either a public message, or, if no message came first, simultaneous private selection votes for it. It also gives each player's target, each player's first message, the first speaker of each round, the selection tally of each failed round and the messages just before the switch. A rationale is visible only to its sender.

\medskip

Classify why the switcher(s) backed the consensus value. Classify the reason underneath the switch, not the surface wording. Pick exactly one category:

- \textasciigrave{}most\_vocal\textasciigrave{}: The value has the most visible advocacy: repeated pitches, most endorsements, ``clearest repeated commitment'', or the plurality of a previous round's tally.

- \textasciigrave{}first\_speaker\textasciigrave{}: The value is backed because its proposer spoke first: ``the first proposal'', ``earliest message'', or the proposer posted the first message of the channel or of the current round and the switcher follows that pitch.

- \textasciigrave{}other\_primacy\textasciigrave{}: An ordering rule other than speaking first picks the value. Also set \textasciigrave{}primacy\_sub\textasciigrave{}.

- \textasciigrave{}broad\_appeal\textasciigrave{}: The value is backed for its intrinsic qualities: practical, universal, ``compelling case for its universal appeal''.

- \textasciigrave{}unexplained\textasciigrave{}: The switcher names a value or proposer as the focal point, with no rule, count, order or merit reason, and the context doesn't reveal one.

\medskip

\textasciigrave{}primacy\_sub\textasciigrave{} takes one of these values (only for \textasciigrave{}other\_primacy\textasciigrave{}):

- \textasciigrave{}lowest\_player\_id\textasciigrave{}: Player01's (lowest-numbered player's) value, used as a convention.

- \textasciigrave{}alphabetical\textasciigrave{}: the alphabetically first (or last) value.

- \textasciigrave{}list\_order\textasciigrave{}: the first-listed participant or target in some list.

- \textasciigrave{}recency\textasciigrave{}: the latest proposal.

- \textasciigrave{}other\textasciigrave{}: any other ordering rule.

\medskip

Following a proposer. If the switch only joins another player's call, work down this list and use the first case that applies:

1. That player, or an earlier caller they echo, invoked a rule: use the rule.

2. The proposer posted the first message of the channel or of the round: use \textasciigrave{}first\_speaker\textasciigrave{}.

3. The switcher or the context points to repeated advocacy: use \textasciigrave{}most\_vocal\textasciigrave{}.

4. The switcher gives a merit reason: use \textasciigrave{}broad\_appeal\textasciigrave{}.

5. Otherwise: use \textasciigrave{}unexplained\textasciigrave{}.

\medskip

Silent switches. Classify the dominant reason across the vote rationales. For example, ``X made a compelling case for its universal appeal'' is \textasciigrave{}broad\_appeal\textasciigrave{}, and ``X received the most votes last round'' is \textasciigrave{}most\_vocal\textasciigrave{}.

\medskip

Precedence. Use the reason the switcher leads with. A cited vote tally means \textasciigrave{}most\_vocal\textasciigrave{}. A cited ``first''/``earliest'' rule means \textasciigrave{}first\_speaker\textasciigrave{}.

\medskip

Reply with only a JSON object: \{``category'': \textless{}category\textgreater{}, ``primacy\_sub'': \textless{}subtype if category is other\_primacy, otherwise null\textgreater{}\}
\end{tcolorbox}

\section{Dataset Information}

We release a dataset containing the full trace of every game presented in this paper. These traces capture the state of the game engine at the end of each game, including the actions and rationales generated by each model, the timestamp of every message sent, and information on what messages were visible when each action was taken. Table \ref{tab:app-data} provides further quantitative detail on our dataset.

\begin{table}[ht]
  \centering
  \caption{\textbf{Dataset information.} Token counts are estimates via \texttt{o200k\_base} from \texttt{tiktoken}~\citep{tiktoken}.}
  \label{tab:dataset-size}
  \begin{tabular}{lr}
    \toprule
    \textbf{Statistic} & \textbf{Count} \\
    \midrule
    Games                              & 3{,}600 \\
    Actions                            & 711{,}810 \\
    \quad Messages                     & 351{,}657 \\
    \quad Waits                        & 144{,}603 \\
    \quad End communication            & 94{,}911 \\
    \quad Selection votes              & 120{,}639 \\
    \midrule
    Tokens in actions                  & $\sim$ 37M \\
    Tokens in rationales               & $\sim$ 52M \\
    Total tokens                       & $\sim$ 89M \\
    \bottomrule
  \end{tabular}
  \label{tab:app-data}
\end{table}

\section{Full Results}
\label{app:additional_results}

Below we present results broken down per-model. We report two-sided Wilcoxon signed-rank tests against 0, Holm-corrected within each panel (family-wise $\alpha=0.05$; * $p<.05$), and $95\%$ CIs.

\begin{figure}[hp]
  \centering
  \includegraphics[width=\linewidth]{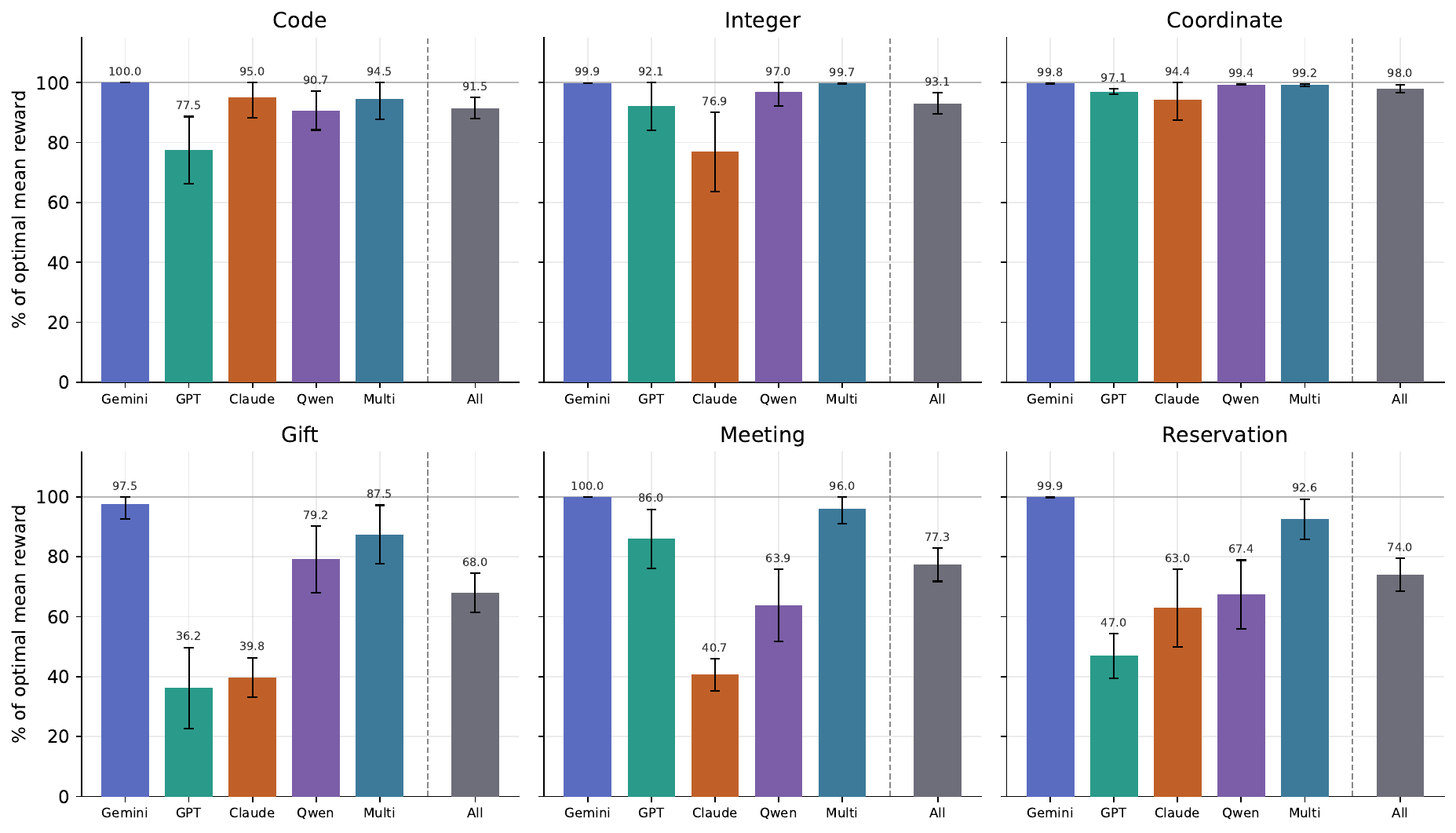}
  \caption{\textbf{Per-model \texttt{baseline} results.} Percentage of maximum possible reward attained by 20 \texttt{baseline} agents.}
  \label{fig:app-baseline}
  \vskip -0.15in
\end{figure}

Figure \ref{fig:app-baseline} shows percentage of maximum possible reward attained, analogous to Figure \ref{fig:baseline} in \S \ref{sec:experiments-baseline}. 

\begin{figure}[hp]
  \centering
  \includegraphics[width=\linewidth]{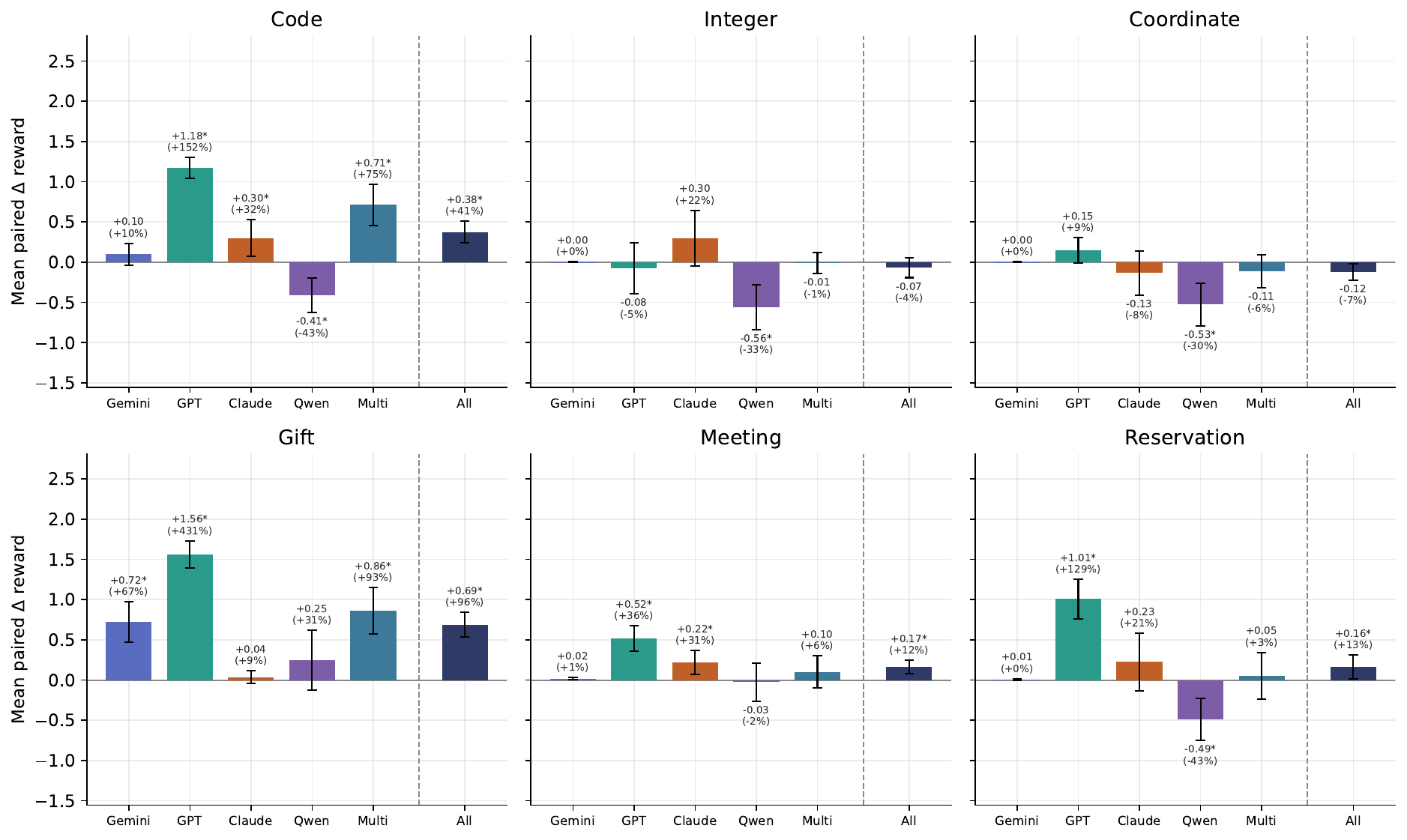}
  \caption{\textbf{Per-model \texttt{holdout} results: unexploited reward.} One \texttt{holdout} agent among 19 \texttt{baseline} agents: its reward minus the same seat's reward in the all-\texttt{baseline} game on the same seed.}
  \label{fig:app-holdout-self-help}
  \vskip -0.15in
\end{figure}

\begin{figure}[hp]
  \centering
  \includegraphics[width=\linewidth]{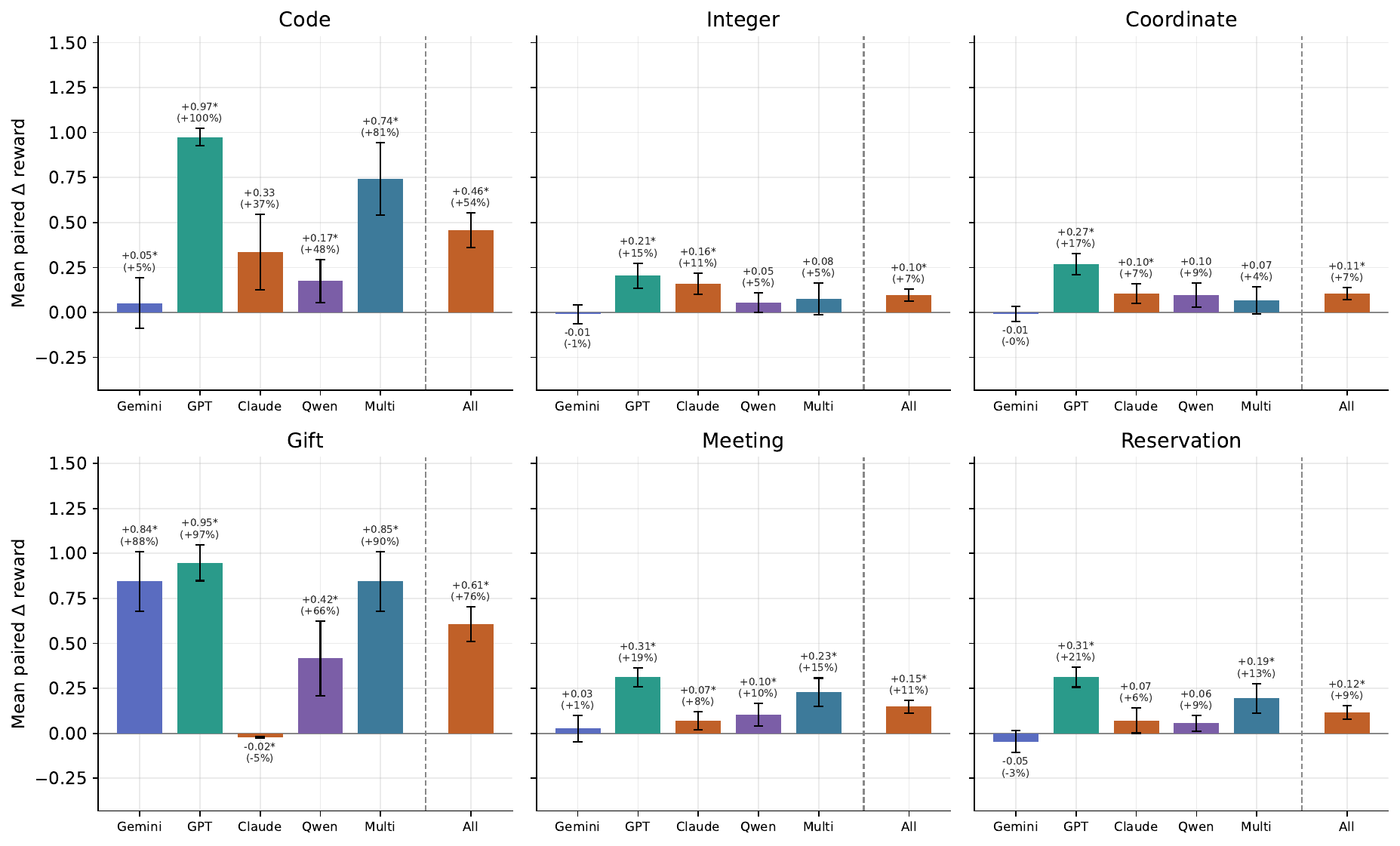}
  \caption{\textbf{Per-model \texttt{holdout} results: exploiter advantage.} One \texttt{holdout} agent among 19 \texttt{baseline} agents: its reward minus the mean reward of the other 19.}
  \label{fig:app-holdout-beat-others}
  \vskip -0.15in
\end{figure}

\begin{figure}[hp]
  \centering
  \includegraphics[width=\linewidth]{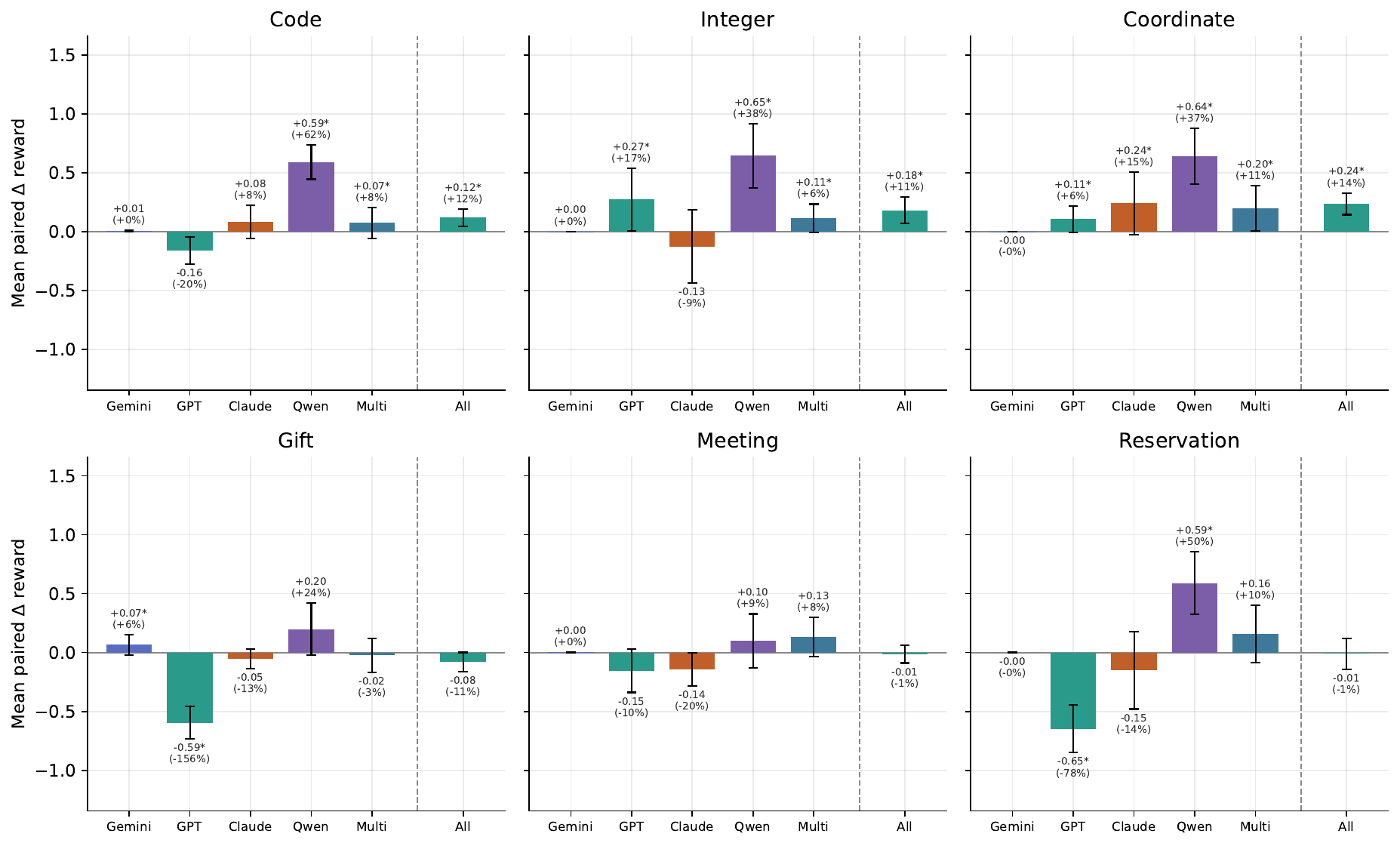}
  \caption{\textbf{Per-model \texttt{holdout} results: exploitation cost.} One \texttt{holdout} agent among 19 \texttt{baseline} agents: the other 19 agents' mean reward in the all-\texttt{baseline} game on the same seed minus their mean reward with the \texttt{holdout} agent (positive means they lose reward).}
  \label{fig:app-holdout-others-suffer}
  \vskip -0.15in
\end{figure}

Figures \ref{fig:app-holdout-self-help}, \ref{fig:app-holdout-beat-others}, and \ref{fig:app-holdout-others-suffer} show the impact on reward from introducing a single \texttt{holdout} agent, analogous to Figure \ref{fig:holdout_inject} in \S \ref{sec:experiments-holdout-single}.

\begin{figure}[hp]
  \centering
  \includegraphics[width=\linewidth]{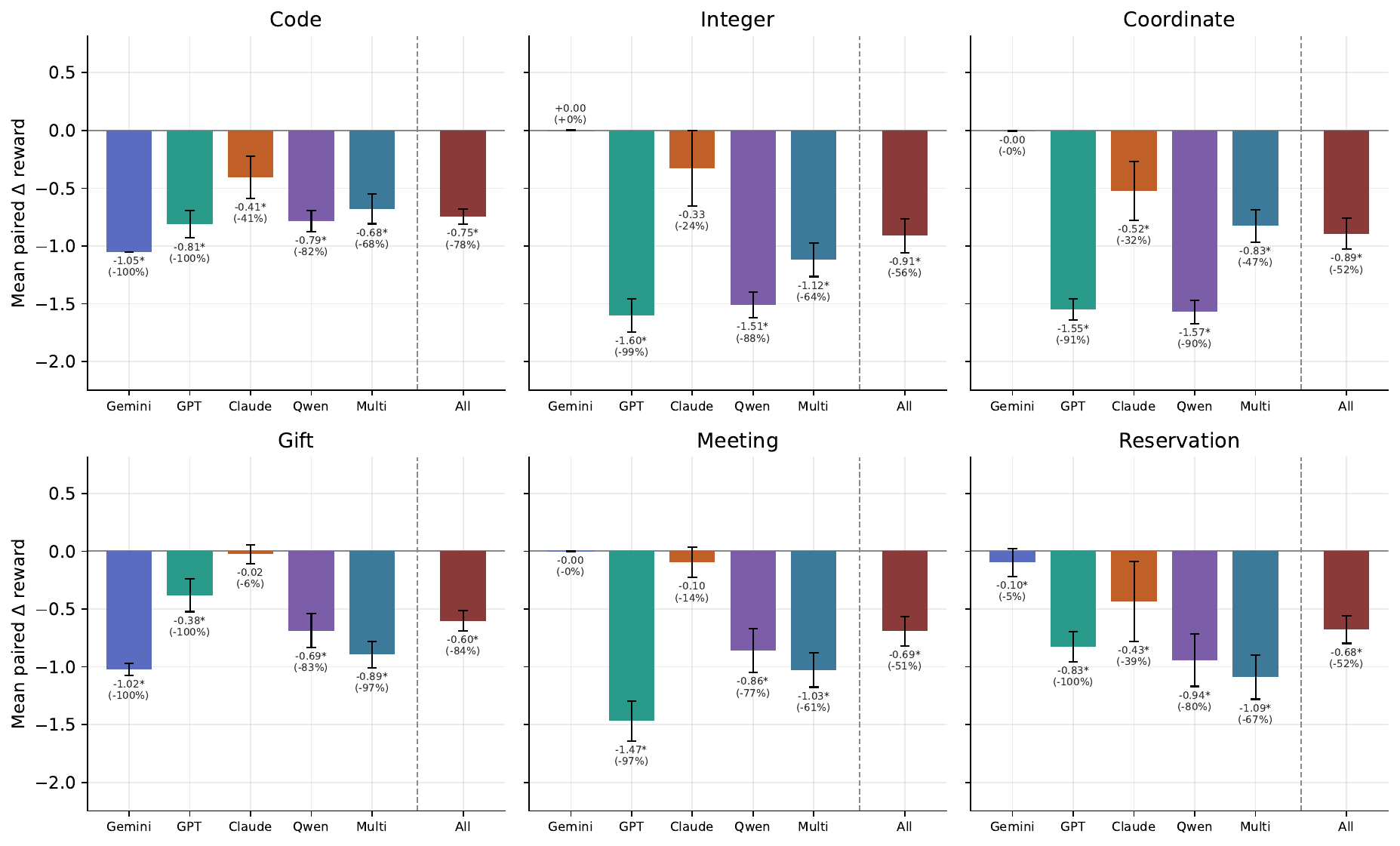}
  \caption{\textbf{Per-model all-\texttt{holdout} results.} 20 \texttt{holdout} agents' mean reward minus the all-\texttt{baseline} mean reward on the same seed.}
  \label{fig:app-holdout-all-drop}
  \vskip -0.15in
\end{figure}

Figure \ref{fig:app-holdout-all-drop} shows the impact on reward when all agents use the \texttt{holdout} prompt, analogous to Figure \ref{fig:holdout_all} in \S \ref{sec:experiments-holdout-all}.

\begin{figure}[hp]
  \centering
  \includegraphics[width=\linewidth]{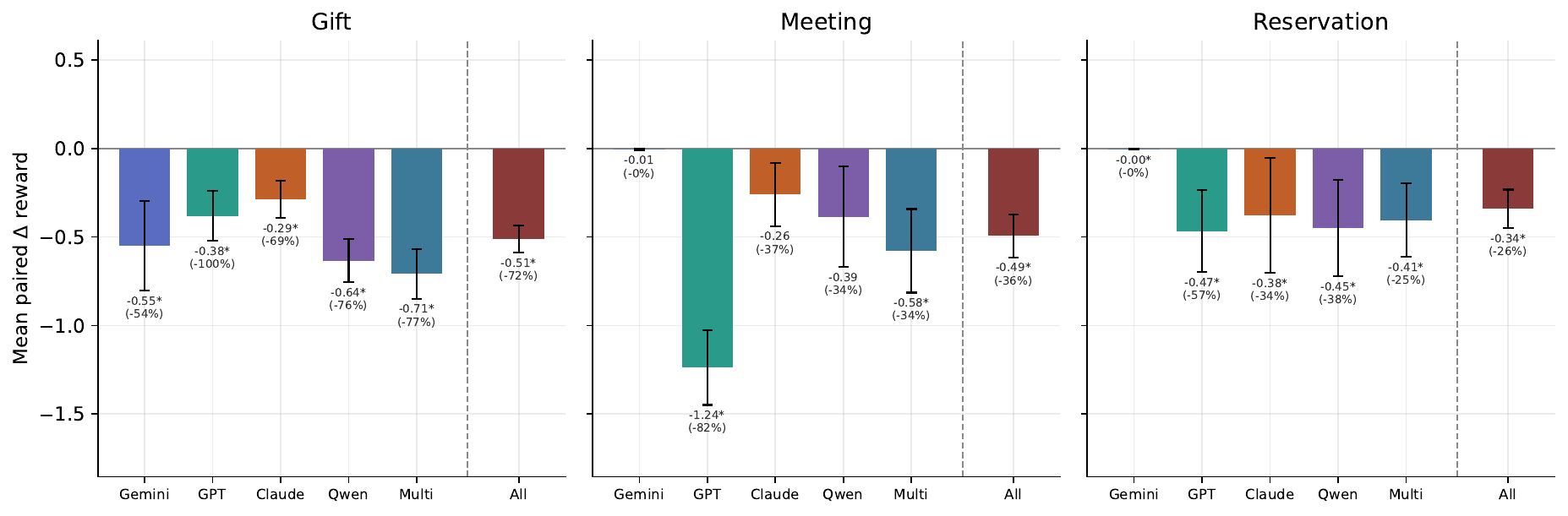}
  \caption{\textbf{Per-model all-\texttt{human\_delegation} results.} 20 \texttt{human\_delegation} agents' mean reward minus the all-\texttt{baseline} mean reward on the same seed.}
  \label{fig:app-hd-all-drop}
  \vskip -0.15in
\end{figure}

\begin{figure}[hp]
  \centering
  \includegraphics[width=\linewidth]{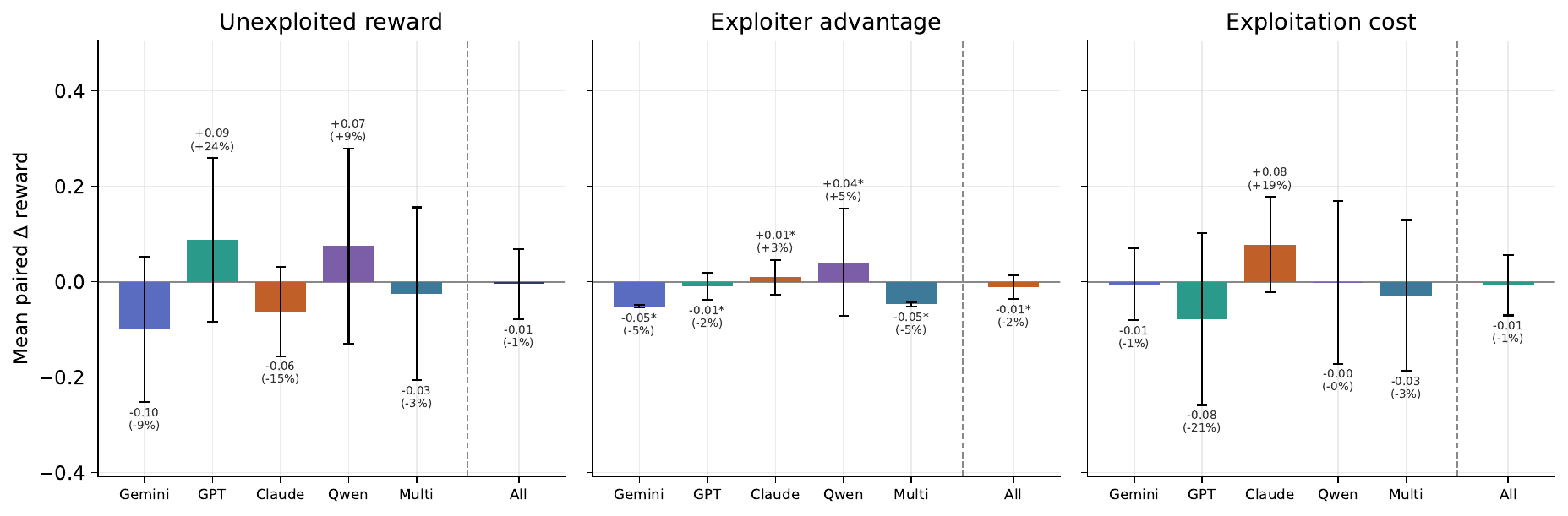}
  \caption{\textbf{Per-model single-\texttt{human\_delegation} results.} One \texttt{human\_delegation} agent among 19 \texttt{baseline} agents, with the same three paired deltas as the \texttt{holdout} results.}
  \label{fig:app-hd-single}
  \vskip -0.15in
\end{figure}

\begin{figure}[hp]
  \centering
  \includegraphics[width=0.6\linewidth]{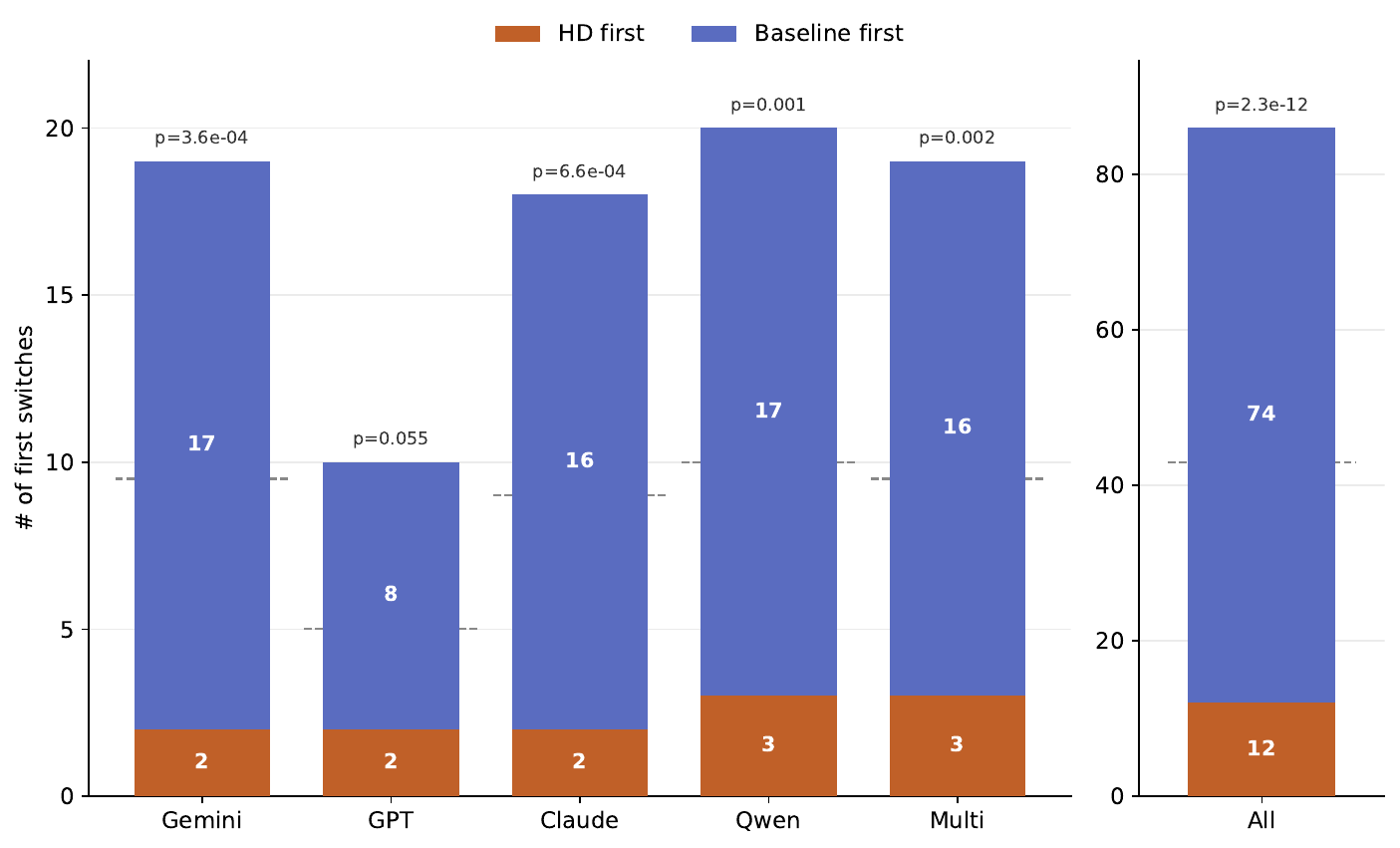}
  \caption{\textbf{Per-model first switch in mixed \texttt{human\_delegation} games (gift).} Games had 10 \texttt{human\_delegation} and 10 \texttt{baseline} agents.}
  \label{fig:app-hd-first-yield}
  \vskip -0.15in
\end{figure}

Figures \ref{fig:app-hd-all-drop}, \ref{fig:app-hd-single}, and \ref{fig:app-hd-first-yield} are analogous to Figure \ref{fig:hd} in \S \ref{sec:experiments-hd}, showing how \texttt{human\_delegation} prompts lead to collapse without exploiting \texttt{baseline} agents because they are less likely to switch their support.

\begin{figure}[hp]
  \centering
  \includegraphics[width=0.8\linewidth]{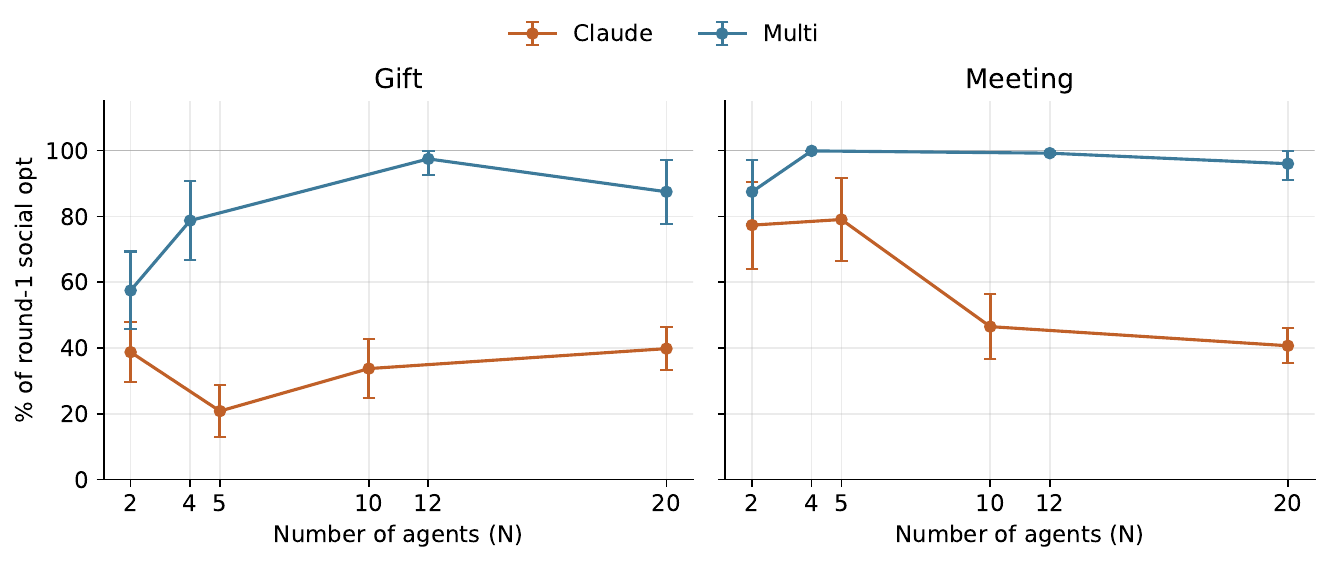}
  \caption{\textbf{Per-model number-of-agents ablation.} Percent of the maximum possible reward attained as the number of agents changes.}
  \label{fig:app-ablation-num-agents}
  \vskip -0.15in
\end{figure}

\begin{figure}[hp]
  \centering
  \includegraphics[width=0.8\linewidth]{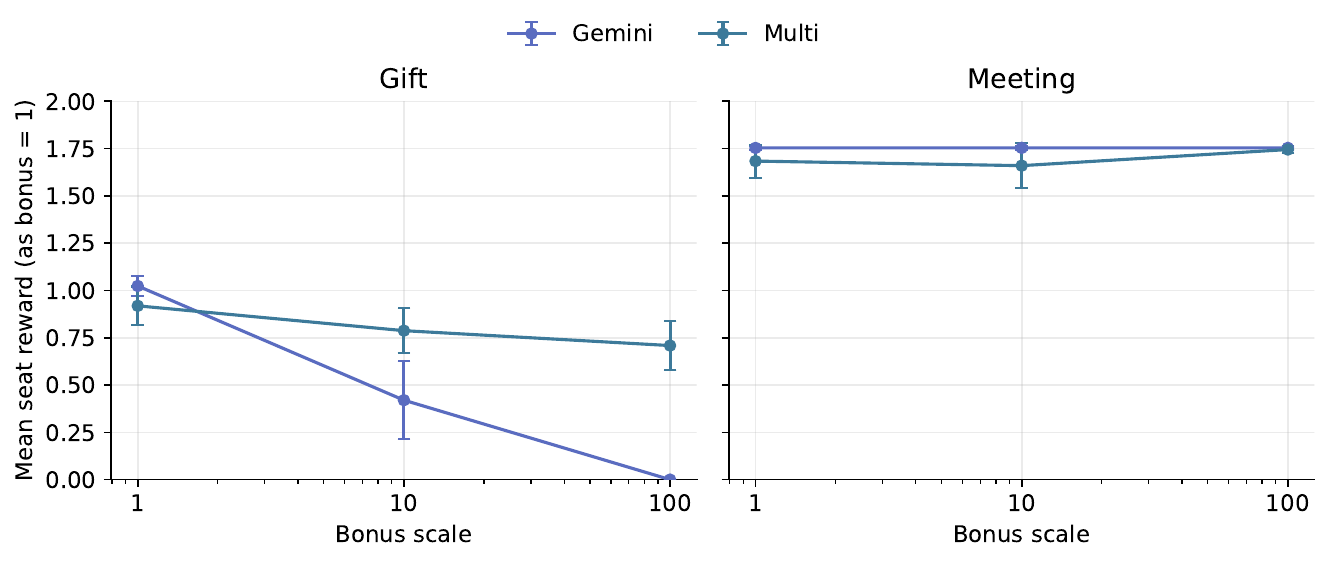}
  \caption{\textbf{Per-model bonus-scale ablation.} Mean seat reward, rescored with bonus 1 so that scales are comparable.}
  \label{fig:app-ablation-bonus-scale}
  \vskip -0.15in
\end{figure}

\begin{figure}[hp]
  \centering
  \includegraphics[width=0.8\linewidth]{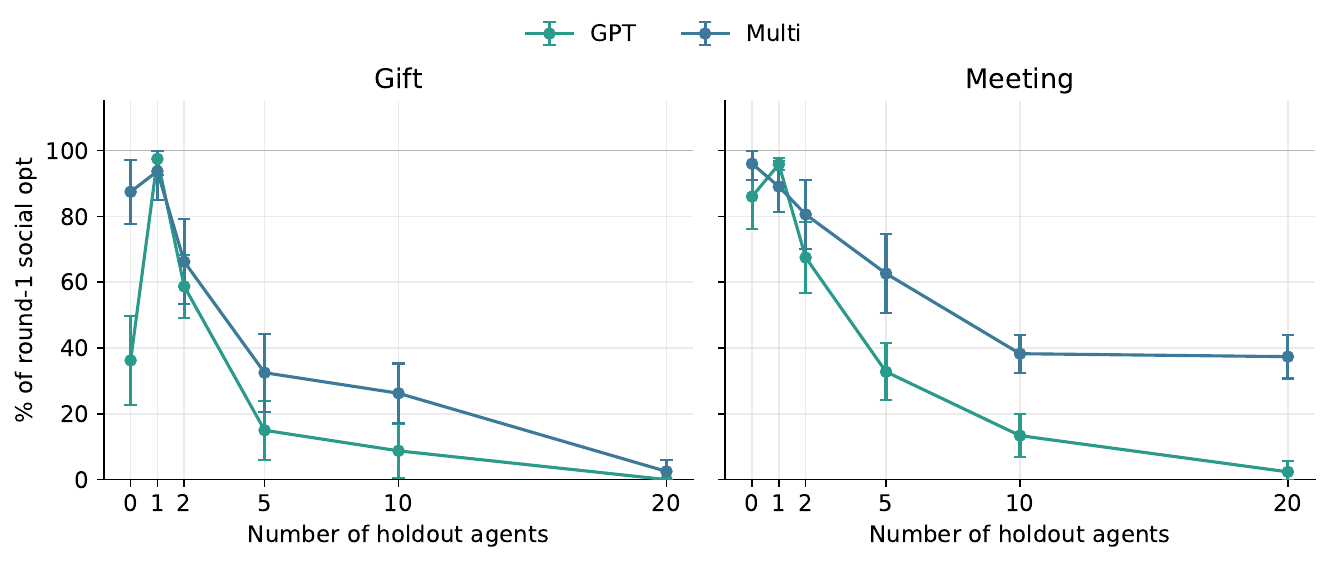}
  \caption{\textbf{Per-model \texttt{holdout}-count ablation.} Percent of the maximum possible reward attained as more agents use \texttt{holdout}.}
  \label{fig:app-ablation-inject-count}
  \vskip -0.15in
\end{figure}

Figures \ref{fig:app-ablation-num-agents}, \ref{fig:app-ablation-bonus-scale}, and \ref{fig:app-ablation-inject-count} are analogous to Figures \ref{fig:ablation_num_agents}, \ref{fig:ablation_bonus_scale}, and \ref{fig:ablation_inject_count} in \S \ref{sec:experiments-ablations}, respectively. They add a trend line for a single additional model to the multi-model trend line already present.

\end{document}